\newif\ifsubmit     
\newif\ifllncs      
\newif\ifexabs      
\newif\ifblind      

\blindfalse

\ifllncs
  \documentclass[runningheads,a4paper]{llncs}

\else
  \documentclass[letterpaper,11pt]{article}
  \usepackage[in]{fullpage}
  \usepackage{setspace}
  \usepackage[margin=1in]{geometry}
\fi

\usepackage{iftex}
\ifPDFTeX
  \usepackage[utf8]{inputenc}
  \usepackage[noTeX]{mmap}
  \usepackage[T1]{fontenc}
\fi
\ifLuaTeX
  \usepackage{luatex85}
  \usepackage[noTeX]{mmap}
\fi

\usepackage{mdframed}
\usepackage{amsmath}
\usepackage{amsfonts}
\usepackage{amssymb}
\usepackage{amsthm}
\usepackage{color}
\usepackage{xspace}

\allowdisplaybreaks[3]

\usepackage{appendix}
\usepackage{algorithm}
\usepackage{algpseudocode}
\usepackage{braket}
\usepackage{comment}
\usepackage{url}
\usepackage{bbm}
\usepackage{multicol}
\usepackage{mdframed}
\usepackage{multirow}
\usepackage{marvosym}
\usepackage[bookmarks]{hyperref}
\usepackage[nameinlink]{cleveref}
\hypersetup{
  colorlinks,
  allcolors=blue
}

\ifllncs

  \spnewtheorem{claim}{Claim}{\bfseries}{\rmfamily}
  \crefname{claim}{claim}{claims}
  \Crefname{claim}{Claim}{Claims}
\else
  \newtheorem{theorem}{Theorem}[section]
  \newtheorem{definition}[theorem]{Definition}

  \newtheorem{lemma}[theorem]{Lemma}
  \newtheorem{corollary}[theorem]{Corollary}

  \newtheorem{claim}[theorem]{Claim}
  \newtheorem*{remark*}{Remark}

  \newtheorem*{theorem*}{Theorem}
  \newtheorem*{lemma*}{Lemma}

\usepackage[style=alphabetic,minalphanames=3,maxalphanames=4,maxnames=99,backref=true]{biblatex}

  \DeclareFieldFormat{eprint:iacr}{Cryptology ePrint Archive: \href{https://ia.cr/#1}{\texttt{#1}}}
  \DeclareFieldFormat{eprint:iacrarchive}{Cryptology ePrint Archive: \href{https://eprint.iacr.org/archive/#1}{\texttt{#1}}}
  \AtEveryBibitem{
    \clearlist{address}
    \clearfield{date}
    \clearfield{isbn}
    \clearfield{issn}
    \clearlist{location}
    \clearfield{month}
    \clearfield{series}
 
    \ifentrytype{book}{}{
      \clearlist{publisher}
      \clearname{editor}
    }
  }
\fi

\usepackage{booktabs}
\usepackage{appendix}
\usepackage{algorithm}
\usepackage{algpseudocode}
\usepackage{braket}
\usepackage{comment}
\usepackage{url}
\usepackage{multicol}
\usepackage{tikz}
\usetikzlibrary{calc,arrows,automata,positioning,fit,decorations.pathreplacing,decorations.pathmorphing}
\usepackage{caption}
\usepackage[caption=false]{subfig}
\usepackage[font=small,labelfont=bf]{caption}
\usepackage{comment}
\usepackage{pifont}
\usepackage{fontawesome5}
\usetikzlibrary{patterns}
\usetikzlibrary{arrows.meta}

\usepackage{dsfont}

\usepackage{enumitem}
\setlist[description]{noitemsep}
\setlist[enumerate]{noitemsep}
\setlist[itemize]{noitemsep}

\usepackage{soul, xcolor, xparse}
\makeatletter
  \ExplSyntaxOn
    \cs_new:Npn \white_text:n #1
    {
      \fp_set:Nn \l_tmpa_fp {#1 * .01}
      \llap{\textcolor{white}{\the\SOUL@syllable}\hspace{\fp_to_decimal:N \l_tmpa_fp em}}
      \llap{\textcolor{white}{\the\SOUL@syllable}\hspace{-\fp_to_decimal:N \l_tmpa_fp em}}
    }
    \NewDocumentCommand{\whiten}{ m }
    {
      \int_step_function:nnnN {1}{1}{#1} \white_text:n
    }
  \ExplSyntaxOff
  
  \NewDocumentCommand{ \varul }{ D<>{5} O{0.2ex} O{0.1ex} +m } {%
    \begingroup
    \setul{#2}{#3}%
    \def\SOUL@uleverysyllable{%
      \setbox0=\hbox{\the\SOUL@syllable}%
      \ifdim\dp0>\z@
      \SOUL@ulunderline{\phantom{\the\SOUL@syllable}}%
      \whiten{#1}%
      \llap{%
        \the\SOUL@syllable
        \SOUL@setkern\SOUL@charkern
      }%
      \else
      \SOUL@ulunderline{%
        \the\SOUL@syllable
        \SOUL@setkern\SOUL@charkern
      }%
      \fi}%
    \ul{#4}%
    \endgroup
  }
\makeatother

\ifblind
    \newcommand{\tom}[1]{}
    \newcommand{\zikuan}[1]{}
\else
    \newcommand{\tom}[1]{{\color{teal} Tom: #1}}
    \newcommand{\zikuan}[1]{{\color{blue} Zikuan: #1}}
\fi

\newcommand{\E}{\mathop{\mathbb{E}}}

\newcommand{\abs}[1]{\left|#1\right|}
\newcommand{\norm}[1]{\left\lVert#1\right\rVert}

\newcommand{\eps}{\varepsilon}

\renewcommand{\kappa}{\ell}

\newcommand{\polylog}{{\sf polylog}}
\newcommand{\poly}{{\sf poly}}

\renewcommand{\ket}[1]{\left|#1\right\rangle}
\renewcommand{\bra}[1]{\left\langle#1\right|}
\newcommand{\ketbra}[2]{\ket{#1}\!\bra{#2}}

\renewcommand{\cal}[1]{\mathcal{#1}}

\newcommand{\brackets}[1]{\left(#1 \right)}

\newcommand{\bit}{{\{0, 1\}}}

\DeclareMathAlphabet\mathbfcal{OMS}{cmsy}{b}{n}

\newcommand{\prob}[1]{{\sf{Pr}}\left[#1\right]}
\newcommand{\probs}[2]{\underset{#1}{\sf{Pr}}\left[#2\right]}

\DeclareFontFamily{U}{skulls}{}
\DeclareFontShape{U}{skulls}{m}{n}{ <-> skull }{}

\renewcommand{\set}[1]{\left\{#1\right\}}
\newcommand{\expect}[1]{\E\left[#1\right]}

\newcommand{\expectc}[2]{\mathop{\mathbb{E}}_{#1}\left[#2\right]}

\newcommand{\QMA}{\mathsf{QMA}}

\newenvironment{boxfig}[2]{\begin{figure}[#1]\fbox{\begin{minipage}{0.97\linewidth}
                        \vspace{0.2em}
                        \makebox[0.025\linewidth]{}
                        \begin{minipage}{0.95\linewidth}
            {{
                        #2 }}
                        \end{minipage}
                        \vspace{0.2em}
                        \end{minipage}}
                        }
                        {\end{figure}}

\newcommand{\dom}{\mathrm{dom}}

\title{$\mathsf{MA}^{\mathrm{cc}}$ Round Hierarchy Theorems}

\ifllncs
\author{Tom Gur}
\institute{University of Cambridge}
\author{Zikuan Huang}
\institute{University of Cambridge}
\else
\ifblind
\author{}
\else
\author{Zikuan Huang  \\ \small{University of Cambridge}}
\fi
\fi

\date{}

\begin{document}

\maketitle

\ifllncs 
\begin{abstract}
\end{abstract}
\else
\begin{abstract}
We establish a strict round hierarchy for Merlin--Arthur communication complexity, resolving a question of Klauck and Podder for promise problems. For every fixed $r\geq 1$, we construct an explicit two-party promise problem of total input length $N$ that admits a public-coin randomized protocol with $r+1$ messages, $O_r(\log N)$ bits of communication, and perfect completeness. With only $r$ messages, even when Merlin sees both inputs and supplies both players with the same classical proof, the total cost of the proof and communication is $N^{\Omega_r(1)}$. Both bounds hold for either prescribed first sender. The lower bound continues to hold when the final message is quantum and the players may use prior entanglement at that stage. Our proof introduces a recursive table-mixing construction and a round reduction that fixes a single proof and uses a collision probability bound to control the fraction of YES inputs that remain certified after each removal.

We also show that every problem in $\mathsf{QMA}^{\mathrm{cc}}$ without prior entanglement admits a protocol of polylogarithmic cost in which Merlin sends a quantum proof to Alice and Alice sends a single classical message to Bob. Our simulation combines Boolean-oracle unitary synthesis with a quantum history-state verification procedure. In particular, the same family of problems witnessing our round hierarchy admits efficient one-way classical verification when Merlin's proof is quantum.
\end{abstract}
\fi

\newpage

\tableofcontents

\newpage
\section{Introduction}\label{sec:intro}
In the two-party communication complexity setting, Alice and Bob receive a pair of inputs $(x,y)$, with $x$ given to Alice and $y$ to Bob. They exchange messages interactively and decide whether $(x,y)$ belongs to a language $L$. A central question is how the number of messages affects the power of the two verifiers. 

Papadimitriou and Sipser proposed an initial form of pointer chasing as a way to study how the number of messages and the choice of first sender affect communication~\cite{papadimitriou1984communication}. The pointer chasing protocol starts from a vertex $v_0$ which is given to Alice, Alice and Bob alternately apply their pointer functions on $f_A,f_B:[m]\to[m]$ to obtain $v_1:=f_B(v_0),v_2=f_A(v_1)\cdots,v_{r+1}=f_B(v_{r})$ (when $r$ is even). To obtain $v_{r+1}$ without Merlin's proof, Alice and Bob needs $r+1$ rounds of communication. {\v D}uri{\v s}, Galil and Schnitger established that in the absence of Merlin's proof, there is a deterministic round hierarchy~\cite{duris1987lower}. The problem they used is finding a length $r+1$ path in a graph which shares some similarity with pointer chasing. Nisan and Wigderson extend that to an exponential separation between adjacent randomized message bounds~\cite{nisan1993rounds} with the pointer chasing problem mentioned above. Subsequent works sharpened the dependence on the path length in different settings.

However, with the presence of Merlin, who can give a proof to Alice and Bob, the landscape changes dramatically. In the $\mathsf{MA}$ communication model introduced by Babai, Frankl and Simon~\cite{babai1986classes}. Alice and Bob receive classical strings $x$ and $y$ of total length $N=\abs{x}+\abs{y}$, respectively. Merlin sees both inputs and gives both players the same classical proof $z$. The players then draw public and independent private coins and exchange at most $r$ alternating messages, with the first sender prescribed in advance. Each transmission counts as one message. The player who receives the last message decides. On each YES input, some proof must make this receiver accept with probability at least $2/3$. On each NO input, every proof must give an acceptance probability at most $1/3$. For the above pointer chasing problem, Merlin can list these vertices in $O\brackets{r\log m}$ bits. Each player checks every edge for which it holds the function, and one bit suffices to combine the checks and test the claimed endpoint. More generally, Merlin can supply the accepting transcript of any deterministic protocol. Each player can verify its own messages against its input and the claimed prefix. The same shortcut works for many protocols that require several rounds of interactions. 

More generally, we can ask whether a short proof can always save one, or even many rounds of communication. More specifically, we ask the following problem:

\begin{center}
    {\it Is there a language $L$ that can be efficiently decided with $r+1$ rounds of communication but cannot be efficiently decided with $r$ rounds of communication even with a proof?}
\end{center}

For the $r=1$ case, Klauck~\cite{klauck2011arthur} established an exponential separation between one-way and two-way MA communication. Subsequently, Klauck and Podder~\cite[Section~5]{klauck2014resultsquantummessages} extended the result to quantum communication and asked whether MA and QCMA communication admit strict round hierarchies separating every pair of consecutive round bounds.

\paragraph{Our result.} We resolve the $\mathsf{MA}$ question affirmatively for promise problems. Write $\mathsf{R}_r\brackets{f}$ for the public-coin randomized cost with no proof and error at most $1/3$. Write $\mathsf{MA}_{r,\mathsf C}\brackets{f}=\mathsf{MA}_r\brackets{f}$ for the maximum proof length plus worst-case verifier communication, minimized over classical MA protocols. In $\mathsf{MA}_{r,\mathsf Q}\brackets{f}$, the protocol consists of at most $r-1$ classical messages followed by one quantum message. The players may first access an input- and proof-independent shared entangled state at this final one-way stage. Each transmitted bit or qubit costs one unit.

\begin{theorem}[Adjacent verifier-message hierarchy]\label{thm:main}
	For every fixed $r\ge1$ there is a constant $d_r$ such that, for all sufficiently large powers of two $t$, there is an explicit partial Boolean function $P_{r,t}$ (YES/NO instances are those $(x,y)$ with $P_{r,t}(x,y)=1/0$) of total input length $t\le N\le t^{d_r}$ satisfying
	\[
		\mathsf{R}_{r+1}\brackets{P_{r,t}}=O_r\brackets{\log t},\qquad \mathsf{MA}_{r,L}\brackets{P_{r,t}}=\Omega_r\brackets{t}\quad\text{for }L\in\set{\mathsf C,\mathsf Q}.
	\]
	The same function satisfies these bounds for either prescribed first sender. The upper protocol accepts every YES input with probability one. 
\end{theorem}

\begin{corollary}[Adjacent verifier-message hierarchy]\label{cor:main}
    The superscript $\mathrm{cc}$ denotes families with total communication polynomial in $\log\brackets{2+N}$. Since $t\ge N^{1/d_r}$, the lower bound exceeds every such polynomial.
    \[
        \mathsf{MA}^{\mathrm{cc}}_r\subsetneq\mathsf{MA}^{\mathrm{cc}}_{r+1},\qquad \mathsf{MA}^{\mathrm{cc}}_{r,\mathsf Q}\subsetneq\mathsf{MA}^{\mathrm{cc}}_{r+1,\mathsf Q}.
    \]
\end{corollary}

This result answers the question asked by Klauck and Podder on whether MA communication admits a hierarchy separating every two consecutive round bounds~\cite[Section~5]{klauck2014resultsquantummessages}.

\paragraph{The power of random coins and the relation with quantum communication complexity}
Klauck and Podder~\cite[Theorem~4.4]{klauck2014resultsquantummessages} proved a one-way separation
\[
    \mathsf{QCMA}^{\mathrm{cc}}_{A\to B}\subsetneq \mathsf{QMA}^{\mathrm{cc}}_{A\to B}.\footnote{In their one-way model Merlin gives the proof to the sender. The sender can include a copy of a classical proof in its message, so the lower bound also holds up to constants when the proof is shared.}
\]
We extend their lower bound on $\mathsf{QCMA}^{\mathrm{cc}}$ one-way communication complexity to a lower bound for $\mathsf{MA}_{r,Q}$, stands for $r-1$ classical message and a quantum message at the end.

The public and private coins drawn after Merlin's proof play an important role in our proof. It changes what Merlin has to predict. The players can use their coins to select a query that a short proof cannot anticipate, so that they still need every message of an interactive protocol. On the other hand, we have $\mathsf{QMA}^{\mathrm{cc}}$, the full-quantum analog of $\mathsf{MA}^{\mathrm{cc}}$, collapsing to a single message~\cite{raz2004power} and there is provably no round hierarchy for it. In fact, based on the recent breakthrough on the unitary synthesis problem by OpenAI~\cite{openai2026unitary}, we also provide a side result here.

\begin{theorem}[$\mathsf{QMA}^{\mathrm{cc}}$ collapses to a short quantum proof and a classical message]\label{thm:qma-classical-message}
    Let $f$ be a partial Boolean function with a bounded-error $\mathsf{QMA}^\mathrm{cc}$ protocol of cost $c$. There is a protocol of cost $\operatorname{poly}(c+1)$ in which Merlin sends a quantum proof to Alice, Alice sends one classical message to Bob, and Bob outputs the answer with no prior entanglement between Alice and Bob. The completeness is at least $2/3$ and the soundness is at most $1/3$. In particular, this restriction preserves $\mathsf{QMA}^{\mathrm{cc}}$ at polylogarithmic cost.
\end{theorem}
\begin{table}[htbp]
    \centering
    \renewcommand{\arraystretch}{1.3}
    \begin{tabular}{lll}
        \toprule
        \textbf{Merlin's proof} & \textbf{Verifier messages} & \textbf{Total cost} \\
        \midrule
        None      & $r+1$ classical messages                       & $O_r(\log N)$ \\
        Classical & $r$ classical messages                         & $N^{\Omega_r(1)}$ \\
        Classical & $r-1$ classical messages followed by one quantum message
                                                                  & $N^{\Omega_r(1)}$ \\
        Quantum   & One classical message                          & $\polylog(N)$ \\
        \bottomrule
    \end{tabular}
    \caption{The power of interaction and quantum proofs for the same family of promise problems $P_{r,t}$, for every fixed $r\geq 1$. The total cost includes both Merlin's proof and the communication between the verifiers. The first and last rows give upper bounds, while the middle two give lower bounds.}
    \label{tab:communication-comparison}
\end{table}
Combining our two results gives a particularly striking comparison, summarized in \Cref{tab:communication-comparison}. For the same family of problems, allowing the last message to be quantum still leaves an exponential separation between $r$ and $r+1$ messages in the presence of a classical proof. Yet allowing Merlin's proof to be quantum reduces the verifier communication to a single classical message of polylogarithmic length. The proof is presented in \Cref{app:qma-classical-message}. This suggests the difference in the existence of a round hierarchy is caused solely by the power of quantum proofs rather than quantum communication. To understand the reason behind it. Two capabilities of the verifier are particularly relevant:
\begin{itemize}
    \item The ability to anticipate the computation. By supplying a candidate transcript, Merlin allows the players to verify a computation without carrying out the entire interaction.
    \item The ability to test the proof at random. Alice and Bob can draw fresh coins after Merlin has committed to the proof.
\end{itemize}
With a classical proof, these two roles are divided between Merlin and the verifiers. If Alice and Bob let Merlin choose their coins, he could bias the outcome in his favor. Yet if the players draw fresh coins themselves, Merlin cannot know in advance which transcript they will need. A quantum proof offers a way to combine these two features. Intuitively, it can encode a superposition in which each random string $i$ is paired with its corresponding transcript $\tau_i$, giving a state of the form
\[
    \propto\sum_{i}\ket{i}\ket{\tau_i}.
\]
The idea is to choose at random between two noncommuting tests on the joint state. One tests coherence across the values of $i$, and the other checks the consistency of the corresponding transcripts. This intuition also suggests two important principles:
\begin{itemize}
    \item The language used to show a $\mathsf{MA}^{\mathrm{cc}}$ round hierarchy should have different `computations' that Merlin can anticipate for different random tapes. Suppose Alice and Bob try to solve an advice-aided problem after fixing their randomness, then one must have the advice depending on the randomness.
    \item A proof of a round hierarchy for $\mathsf{MA}^{\mathrm{cc}}$ needs to treat Merlin's proof and Alice's opening message differently.
\end{itemize}
These two principles will be more clear once we present our idea in the technical overview.

We conjecture that our problem also separates $\mathsf{QCMA}^{\mathrm{cc}}_r$ from $\mathsf{QCMA}^{\mathrm{cc}}_{r+1}$. Together with the round collapse for $\mathsf{QMA}^{\mathrm{cc}}$, this would also separate $\mathsf{QMA}^{\mathrm{cc}}_r$ from $\mathsf{QCMA}^{\mathrm{cc}}_r$. Our round reduction relies on the opening message being classical, and we do not yet know how to extend it to quantum opening messages. Establishing a full $\mathsf{QCMA}^{\mathrm{cc}}$ round hierarchy therefore remains beyond the scope of our current approach.

\paragraph{Why the usual round reduction does not apply directly.}
Here are some examples for previous techniques.
\begin{itemize}
    \item \emph{Fixing the coins.} Classical round lower bounds often reduce randomized protocols to deterministic ones under a hard input distribution~\cite{nisan1993rounds,sen2008predecessor}. The above comparison with $\mathsf{QMA}^{\mathrm{cc}}$ also helps explain why this type of techniques can be difficult to apply directly. For a fixed input, the optimal MA acceptance probability is $\max_z\Pr_\rho[V(z,\rho)=1]$, where $V$ is the acceptance predicate and $\rho$ denotes the coins. Allowing Merlin to choose $z$ separately for each $\rho$ gives $\Pr_\rho[\exists z\; V(z,\rho)=1]$, the AM order of play~\cite{klauck2011arthur}. This change alone destroys the separation. For each random tape of our $(r+1)$-message upper protocol, Merlin can supply a claimed accepting transcript in $O_r(\log t)$ bits. The players verify it with one bit of communication. A valid accepting transcript exists exactly when the original protocol accepts on that tape. Thus for every input distribution, some fixed tape gives a one-message protocol with a proof and distributional error at most $1/3$. A lower bound must therefore retain the requirement that each YES input have a single proof that works on at least two thirds of the tapes.
    \item \emph{Conditioning on a transcript.} The pointer-chasing lower bounds of Nisan and Wigderson~\cite{nisan1993rounds} and Yehudayoff~\cite{yehudayoff2020pointer} use the fact that a deterministic transcript prefix defines a rectangle. Conditioning a product distribution on this rectangle preserves independence. This remains true of the verifier's transcript for each fixed proof and random tape. Conditioning on the event that Merlin \emph{chooses} a particular proof is different. For example, if Merlin reports the single bit $z=x_1\oplus y_1$, conditioning on $z=0$ makes two initially independent uniform bits perfectly correlated.
    \item \emph{Eliminating the first message.} The round elimination lemma of Miltersen, Nisan, Safra, and Wigderson~\cite{miltersen1998asymmetric} and its information-theoretic refinement by Sen and Venkatesh~\cite{sen2008predecessor} exploit the first sender's uncertainty about which coordinate matters. Suppose Alice holds independent uniform bits $X_1,\ldots,X_m$ and Bob holds an independent uniform index $J\in[m]$. Without a proof, a one-bit opening message $M$ satisfies $I(X_J;M\mid J)=m^{-1}\sum_{i=1}^m I(X_i;M)\le H(M)/m\le 1/m$. To decide whether $X_J=1$, let Merlin announce an index $j$, let Alice send $M=X_j$, and let Bob accept exactly when $j=J$ and $M=1$. With the honest proof $j=J$, the same mutual information is one full bit. In fact, the pointer chasing problem and this problem share the same problem, they do not satisfy our first principle as the advice for different random tapes are the same.
\end{itemize}

\paragraph{Organization} The technical overview develops the construction from a simultaneous exchange with a proof given only to Alice. \Cref{sec:preliminaries} defines the communication model and certified mass. \Cref{sec:nested-table-mixing} constructs Nested Table Mixing and proves the one-way bounds. \Cref{sec:round-reduction} proves the reduction, and \Cref{sec:ma-hierarchy} concludes the hierarchy theorem for both types of final message. Finally, \Cref{app:qma-classical-message} proves that $\mathsf{QMA}^\mathrm{cc}$ collapses to a short quantum proof and a classical message.

\paragraph{AI Disclosure.}
The proofs in this paper were developed by the author through a series of interactions with OpenAI GPT 6.2 Astra. The author's original goal was to separate $\mathsf{QMA}^{\mathrm{cc}}$ from $\mathsf{QCMA}^{\mathrm{cc}}$. As a first step, the author considered separating $\mathsf{MA}^{\mathrm{cc}}$ from the variant of $\mathsf{QMA}^{\mathrm{cc}}$ in which Alice and Bob communicate only classically. In the course of this investigation, GPT 6.2 Astra provided a proof that every problem in $\mathsf{QMA}^{\mathrm{cc}}$ admits a protocol with a short quantum proof and a single short classical message, even without prior entanglement. The two principles above were inspired by this result.

In a separate line of investigation, the author sought to establish a lower bound for the simplest nontrivial model considered in the technical overview, in which Alice and Bob simultaneously exchange one message each and only Alice receives Merlin's proof. Guided by the principles discussed above, the author developed the table-mixing idea while attempting to extend this lower bound to the setting in which Bob also receives the proof. The technical overview presents the author's intuition behind the construction, and the prompts provided to GPT 6.2 Astra followed the reasoning described therein. GPT 6.2 Astra subsequently generalized the argument to multiple rounds and produced the \TeX{} source of the proofs presented in this paper.

The introduction and technical overview were drafted with the assistance of GPT 6.2 Astra following the author's narrative, and the model also assisted with polishing the exposition. The author verified the proofs and revised portions of the manuscript for clarity. The author takes full responsibility for the correctness and presentation of the work.
\paragraph{Acknowledgments.} ZH is supported by ERC Grant 101163189.

\section{Technical overview}\label{sec:technical_overview}

Suppose Bob holds a large table and Alice knows which entries she needs. If Alice speaks first, she can ask for just one of them. What can Bob tell her if he has to speak first? We start with an example in which Alice needs one column and Merlin can tell Bob which one. We then let Alice mix entries from different columns. The key to the lower bound is that we can simulate Bob's opening message on a large family of tables \emph{before choosing the mixing rule}. We can then choose the rule so that the remaining messages solve the problem one level down.

\paragraph{A simultaneous exchange with a one-sided proof.}
For the first step, consider a variant of the model. Merlin sees both inputs but gives a classical proof to Alice alone. The players then draw their coins and simultaneously send one message each. Both must accept. Bob can use Alice's message in his decision, but he sees neither her message nor the proof when he sends his own. If we allow the message from Alice to Bob to be a quantum message, then this will be the minimum non-trivial model that we don't know how to prove a lower bound previously.

Let $t$ be a parameter, put $M=\poly(t)$, and let $\cal{I}$ be the family of $t$-element subsets of $[M]$. Alice holds an index $J\in\bit^n$ and a Boolean table $A$ on $[M]$ with $M/16$ ones. Bob holds one set $I_j\in\cal{I}$ for each $j\in\bit^n$ where $\cal{I}=\binom{[M]}{t}$ is the set of all subsets of $[M]$ of size $t$. Think of each set as a column of $t$ locations in $A$. We are promised that the fraction of ones in the column indexed by $J$ satisfies
\[
	\rho\brackets{A,I_J}=\frac{1}{t}\sum_{u\in I_J}A\brackets{u}
	\begin{cases}
		=1 & \text{on YES inputs},\\
		\le 1/3 & \text{on NO inputs}.
	\end{cases}
\]
With two successive messages, Alice sends $J$ and Bob returns a uniform element of $I_J$. Alice checks the bit at that location and Bob always accepts. This costs $n+\log M$ bits and succeeds without Merlin. In a simultaneous exchange Bob must prepare the same reply for every possible $J$.

\paragraph{Why a short simultaneous exchange cannot suffice.}
Suppose a short simultaneous protocol exists. Alice sends her message before seeing Bob's. She needs his message only to decide whether to accept. If she could reconstruct it locally, she could append her acceptance bit to her message and let Bob check both verdicts. The key is to \emph{make Bob's message predictable while leaving many possible choices of test locations}.

Write $\set{I_j}_{j\in\set{0,1}^n}$ for Bob's table. We sample a short list of tapes specifying all public and private coins. By concentration, a union bound, and averaging, we can fix a list of random tapes that works for a constant fraction of Bob's tables. For this fraction of Bob's tables, the list works for all Alice's inputs. For each such table, sampling uniformly from the list instead of sampling a uniform random tape changes the joint acceptance probability by at most a small additive error, simultaneously for every input to Alice and every proof.

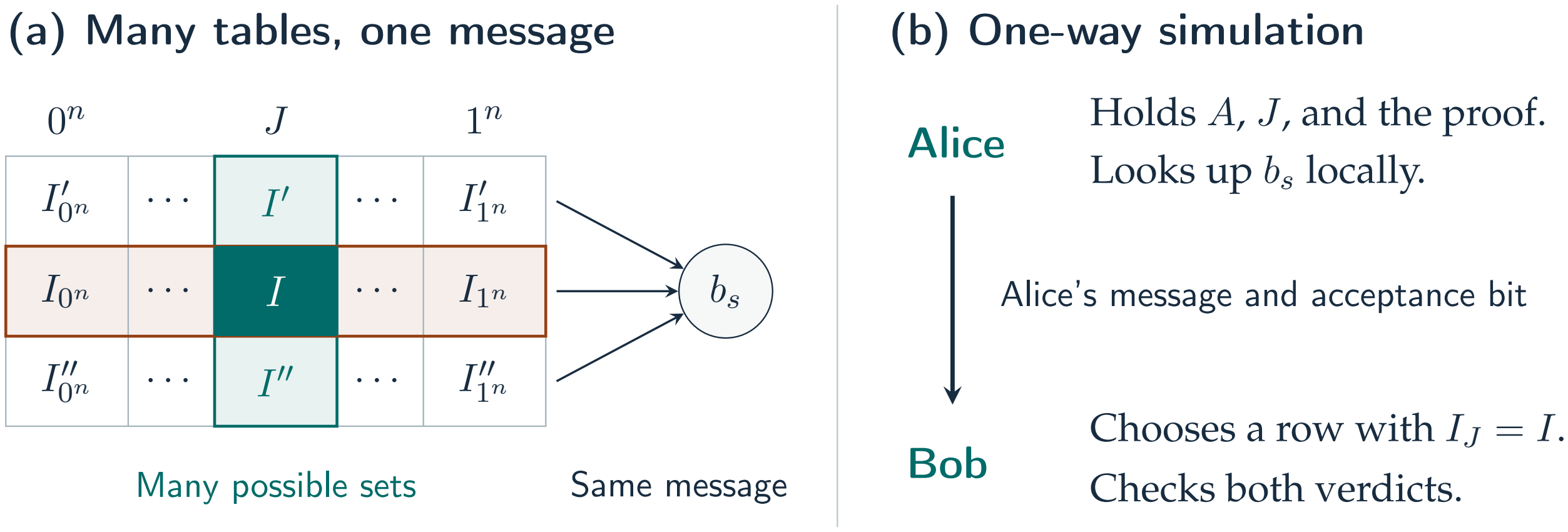
\begin{figure}[htbp]
    \centering
    \begingroup
    \definecolor{ntmInk}{HTML}{182C40}
    \definecolor{ntmTeal}{HTML}{006B68}
    \definecolor{ntmRust}{HTML}{954014}
    \definecolor{ntmRule}{HTML}{A5B4BC}
    \resizebox{\linewidth}{!}{%
    \begin{tikzpicture}[x=1pt,y=-1pt,>=stealth,
        every node/.style={text=ntmInk,inner sep=0pt,font=\normalsize},
        heading/.style={anchor=west,font=\sffamily\bfseries\large},
        note/.style={font=\sffamily\small},
        party/.style={anchor=west,font=\sffamily\bfseries\large,text=ntmTeal}]
        \node[heading] at (0,8) {(a) Many tables, one message};
        \draw[ntmRule!75] (231,0) -- (231,145);
        \node[heading] at (245,8) {(b) One-way simulation};
        \foreach \x/\lab in {17/{0^n},75/{J},133/{1^n}}
            \node at (\x,32) {$\lab$};
        \fill[ntmTeal!9] (58,42) rectangle (92,117);
        \fill[ntmRust!9] (0,67) rectangle (150,92);
        \draw[ntmRule,thin] (0,42) rectangle (150,117);
        \foreach \y in {67,92} \draw[ntmRule,thin] (0,\y) -- (150,\y);
        \foreach \x in {34,116} \draw[ntmRule,thin] (\x,42) -- (\x,117);
        \draw[ntmTeal,thick] (58,42) rectangle (92,117);
        \draw[ntmRust,thick] (0,67) rectangle (150,92);
        \fill[ntmTeal] (58,67) rectangle (92,92);
        \foreach \y in {54.5,79.5,104.5}
            \foreach \x in {46,104} \node at (\x,\y) {$\cdots$};
        \foreach \x/\idx in {17/{0^n},133/{1^n}} {
            \node at (\x,54.5) {$I'_{\idx}$};
            \node at (\x,79.5) {$I_{\idx}$};
            \node at (\x,104.5) {$I''_{\idx}$};
        }
        \node[text=ntmTeal] at (75,54.5) {$I'$};
        \node[text=white,font=\large] at (75,79.5) {$I$};
        \node[text=ntmTeal] at (75,104.5) {$I''$};
        \node[draw=ntmInk,fill=ntmInk!4,circle,minimum size=26pt] (reply) at (200,79.5) {$b_s$};
        \foreach \y in {54.5,79.5,104.5}
            \draw[ntmInk,semithick,->] (153,\y) -- (reply);
        \node[note,text=ntmTeal] at (75,134) {Many possible sets};
        \node[note] at (187,134) {Same message};
        \node[party] at (250,38) {Alice};
        \node[anchor=west] at (301,31) {Holds $A$, $J$, and the proof.};
        \node[anchor=west] at (301,47) {Looks up $b_s$ locally.};
        \draw[ntmInk,very thick,->] (263,53) -- (263,111);
        \node[anchor=west,note] at (276,81) {Alice's message and acceptance bit};
        \node[party] at (250,127) {Bob};
        \node[anchor=west] at (301,118) {Chooses a row with $I_{J}=I$.};
        \node[anchor=west] at (301,134) {Checks both verdicts.};
    \end{tikzpicture}%
    }
    \endgroup
    \caption{Each row is a possible table in $\mathcal D$. Bob selects a row with $I_{J}=I$. On tape $\rho_s$ all rows give the same message $b_s$, so Alice need not know which row he selected.}
    \label{fig:simultaneous-to-one-way}
\end{figure}

Group these tables by the list of messages Bob sends on the list of sampled tapes. Two tables are in the same group iff Bob, on either table, outputs the same message on every tape in the list. Since Bob sees neither the proof nor Alice's message before he speaks, this grouping depends only on his table. Let $\mathcal D$ be a largest group. As shown in \Cref{fig:simultaneous-to-one-way} (a), There are many possible Bob's table $\set{I_j}_{j\in\set{0,1}^n}$ that shares the same message, but have different $I_{J}$ for Alice's input $J$ by counting argument. 

This gives a one-way protocol for a problem that is similar to the \texttt{MajIx} problem in~\cite{klauck2014resultsquantummessages} with one message from Alice to Bob. As illustrated by \Cref{fig:simultaneous-to-one-way} (b), Alice holds $A$ and uses the fixed index $J$. Bob completes his input $I$ to a table in $\mathcal D$ with $I_{J}=I$, rejecting if none exists.

On every NO input, acceptance remains low for every proof. Under the YES distribution, $I$ is uniform on $\mathcal I$ by symmetry, so Bob can complete the table on a constant fraction of YES inputs. Each surviving pair admits a proof with high acceptance probability. Then we invoke a similar technique used in~\cite{klauck2014resultsquantummessages} to show that such one-way protocol cannot exist unless the communication is large. Thus we get a contradiction. Note that the whole argument does not care about whether Alice's message to Bob is quantum or classical. So we obtain results for both types of message.

\paragraph{A shared proof can name the column.}
The argument breaks as soon as Bob also sees the proof. Merlin can send both players a purported index $J'$. Bob sends a uniform element of $I_{J'}$ and always accepts. Alice sends the empty word and accepts exactly when $J'=J$ and the sampled bit is one.

\begin{figure}[ht]
	\centering
	\resizebox{.97\linewidth}{!}{%
		\begin{tikzpicture}[x=1cm,y=1cm,font=\small,text=black!80]
			\definecolor{overviewteal}{HTML}{176A70}
			\definecolor{overviewfill}{HTML}{D9EFF0}
			\foreach \offset/\heading in {0/{One common column},7.7/{One selector per row}}{
				\begin{scope}[shift={(\offset,0)}]
					\node[anchor=west,font=\sffamily\bfseries\small] at (0,3.03) {\heading};
					\foreach \row/\idx in {1.56/1,.78/i,0/t}{
						\node[anchor=east] at (-.08,{\row+.39}) {$\idx$};
						\foreach \x in {0,1.20,2.40,3.60,4.80}{\draw[draw=black!42] (\x,\row) rectangle ++(1.20,.78);}
						\foreach \x in {1.8,4.2}{\node at (\x,{\row+.39}) {$\cdots$};}
					}
				\end{scope}
			}
			\node at (3,2.65) {$J$};
			\foreach \row/\idx in {1.56/1,.78/i,0/t}{
				\draw[draw=overviewteal,fill=overviewfill,thick] (2.4,\row) rectangle ++(1.20,.78);
				\node at (3,{\row+.39}) {$F_{\idx}\brackets{J}$};
			}
			\foreach \x/\row/\idx in {7.7/1.56/1,12.5/.78/i,10.1/0/t}{
				\draw[draw=overviewteal,fill=overviewfill,thick] (\x,\row) rectangle ++(1.20,.78);
				\node at ({\x+.60},{\row+.39}) {$F_{\idx}\brackets{T_{\idx}}$};
				\node at ({\x+.60},2.65) {$T_{\idx}$};
			}
		\end{tikzpicture}}
	\caption{Bob sees the entire array. Alice knows which cells to shade. On the left Merlin can specify all the shaded cells by naming $J$. On the right Alice chooses a column in each row, and different rows may use the same column. We show three rows and omit the masks.}
	\label{fig:overview-mixing}
\end{figure}
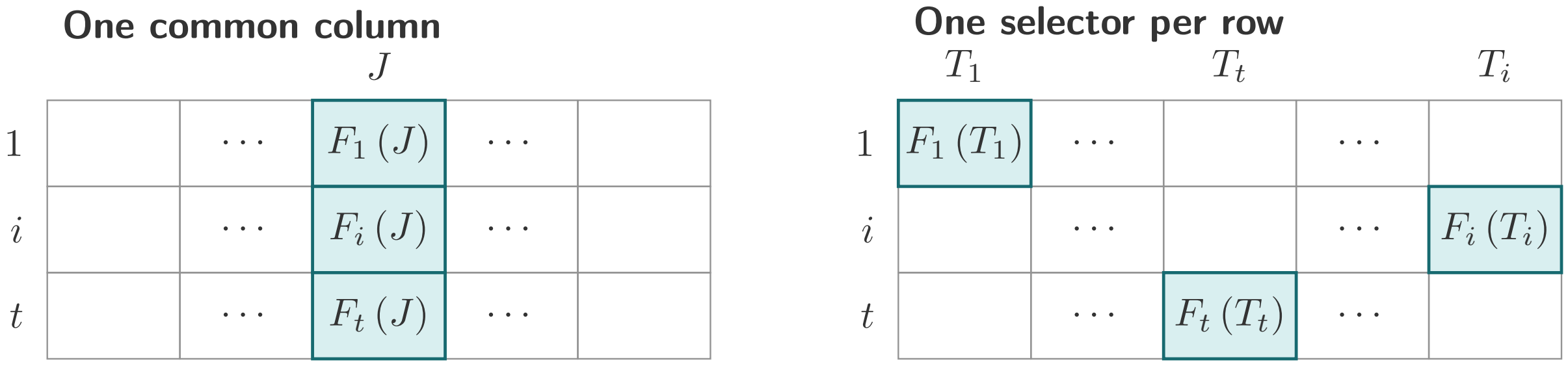

\paragraph{Mixing the columns.}
Recall that our first principle in \Cref{sec:intro} is that we must have different advice for different random tapes. Here is how it is applied. Instead of choosing Bob's column according to Alice's input $J$, we choose Bob's column according to a mixing rule held by Alice. Write $F_i\brackets{j}$ for the $i$th element of $I_j$ (in the actual construction we sampled $F$ randomly and $I_j$ may contain duplications). View Bob's input as a table with row numbered in $i$ and columns numbered in $j$. In our current construction Alice gets $J$ and Bob's subset is the $J$-th column of the table. Now we give Alice a mixing rule $T\in[U]^t$, meaning that Bob's actual column has its $i$th row element being the $i$th element of $I_{T_i}=F_i(T_i)$. As illustrated in \Cref{fig:overview-mixing}, the selected cells form the \emph{useful sub-table}
\[
	F\brackets{T}=\brackets{F_1\brackets{T_1},\ldots,F_t\brackets{T_t}}.
\]
Only these $t$ out of $tU$ cells affect the answer. Repeated locations count once for each row in which they occur.

The full construction also gives Alice a mask $P_i$ for each row. We identify locations with $\log M$-bit strings and test $y_i=F_i\brackets{T_i}\oplus P_i$. For a uniform public $i$, Alice sends $\brackets{T_i,P_i}$, Bob returns $y_i$, and Alice checks $A\brackets{y_i}$. As before, all $t$ tests pass on a YES input and at most $t/3$ pass on a NO input. This is the level-two sampler of \Cref{def:nested-table-mixing} with Alice and Bob interchanged.

Call the player opposite the sampler's first sender the \emph{hard starter}. Here it is Bob. Even if he knows the sampled row $i$, he cannot tell from $F$ which of the $U$ cells in that row belongs to the useful sub-table. Changing $T_i$ moves the shaded cell in \Cref{fig:overview-mixing} without changing a single bit of Bob's input. Alice needs only $\log U$ bits to identify that cell once $i$ is known. Merlin commits before $i$ is drawn, and listing all selectors would cost $t\log U$ bits. But Merlin sees both inputs. Could a much shorter proof still help Bob answer a random query?

\paragraph{Removing Bob's opening message.}
Suppose there is a short protocol in which Bob speaks first, Alice replies, and Bob decides. Can we again make Bob's message predictable? This time Bob sees Merlin's proof, and Alice needs his message to prepare her reply. We will \emph{fix Bob's opening message before choosing which cells Alice will use} and recover a one-way protocol that works on sufficiently many YES inputs.

\begin{figure}[htbp]
    \centering
    \begingroup
    \definecolor{ntmInk}{HTML}{182C40}
    \definecolor{ntmTeal}{HTML}{176A70}
    \definecolor{ntmFill}{HTML}{D9EFF0}
    \definecolor{ntmGrey}{HTML}{E6EDF1}
    \definecolor{ntmRule}{HTML}{A5B4BC}
    \definecolor{ntmRust}{HTML}{954014}
    \resizebox{.98\linewidth}{!}{%
    \begin{tikzpicture}[x=1pt,y=-1pt,>=stealth,
        every node/.style={text=ntmInk,inner sep=0pt,font=\normalsize},
        heading/.style={font=\sffamily\bfseries\large},
        note/.style={font=\sffamily\small},
        ordinary/.style={fill=ntmGrey,draw=ntmRule},
        certified/.style={fill=ntmTeal,draw=ntmTeal}]
        \node at (222,7) {For a membership YES pair $(A,y)$, Alice samples a uniform rule $T$.};
        \draw[ntmRule,thick,->] (222,17) -- (222,22) -| (105,34);
        \draw[ntmRule,thick,->] (222,22) -| (339,34);
        \node[heading] at (105,46) {(a) Choose the table first};
        \node[heading] at (339,46) {(b) Choose the mask first};
        \node at (105,66) {Alice samples $F$ uniformly from $\mathcal D$, computes };
        \node at (339,66) {Alice samples $P$ uniformly from $[M]^t$.};
        \node at (105,84) {$\xi=F(T),P=\xi\oplus y$ (unable to do without $y$).};
        \node at (339,84) {Bob computes $\xi=P\oplus y$ and chooses table $F$.};
        \draw[ntmRule!75] (222,37) -- (222,171);
        \foreach \pos/\side/\kind in {0/18/ordinary,21/51/certified,75/17/ordinary,
            95/14/ordinary,112/22/ordinary,137/39/certified,179/19/ordinary,201/12/ordinary}
            \draw[\kind] (\pos,150) rectangle ++(\side,-\side);
        \foreach \pos/\kind in {234/ordinary,261/certified,288/ordinary,315/ordinary,
            342/ordinary,369/certified,396/ordinary,423/ordinary}
            \draw[\kind] (\pos,150) rectangle ++(24,-24);
        \draw[white,<->,thick] (23,107) -- (70,107);
        \node[fill=ntmTeal,text=white,inner sep=1pt] at (46.5,106) {$p$};
        \node[text=white] at (46.5,130) {$p^2$};
        \node[note] at (106.5,164) {Tuple probability $\pi_T(\xi)$};
        \node[note] at (340.5,164) {Tuple probability $1/M^t$};
        \draw[ntmRule,thick,->] (105,176) |- (222,182) -- (222,191);
        \draw[ntmRule,thick] (339,176) |- (222,182);
        \fill[ntmFill,rounded corners=3pt] (0,194) rectangle (447,232);
        \node at (223.5,205) {Use the representative $F$ with $F(T)=\xi$, rejecting if none exists.};
        \node at (223.5,222) {Alice gets $(A,P,T)$.\qquad Bob gets $F$.};
    \end{tikzpicture}}
    \endgroup
    \caption{Two ways to generate $(A,P,T,F)$. For fixed $A,y,T$, the tuples appear in the same order on both sides. A tuple of probability $p$ has a square of area $p^2$. Dark squares mark the tuples certified by the fixed proof. Their total width gives the success probability. The total area of \emph{all} squares gives the collision probability.}
    \label{fig:overview-collision}
\end{figure}
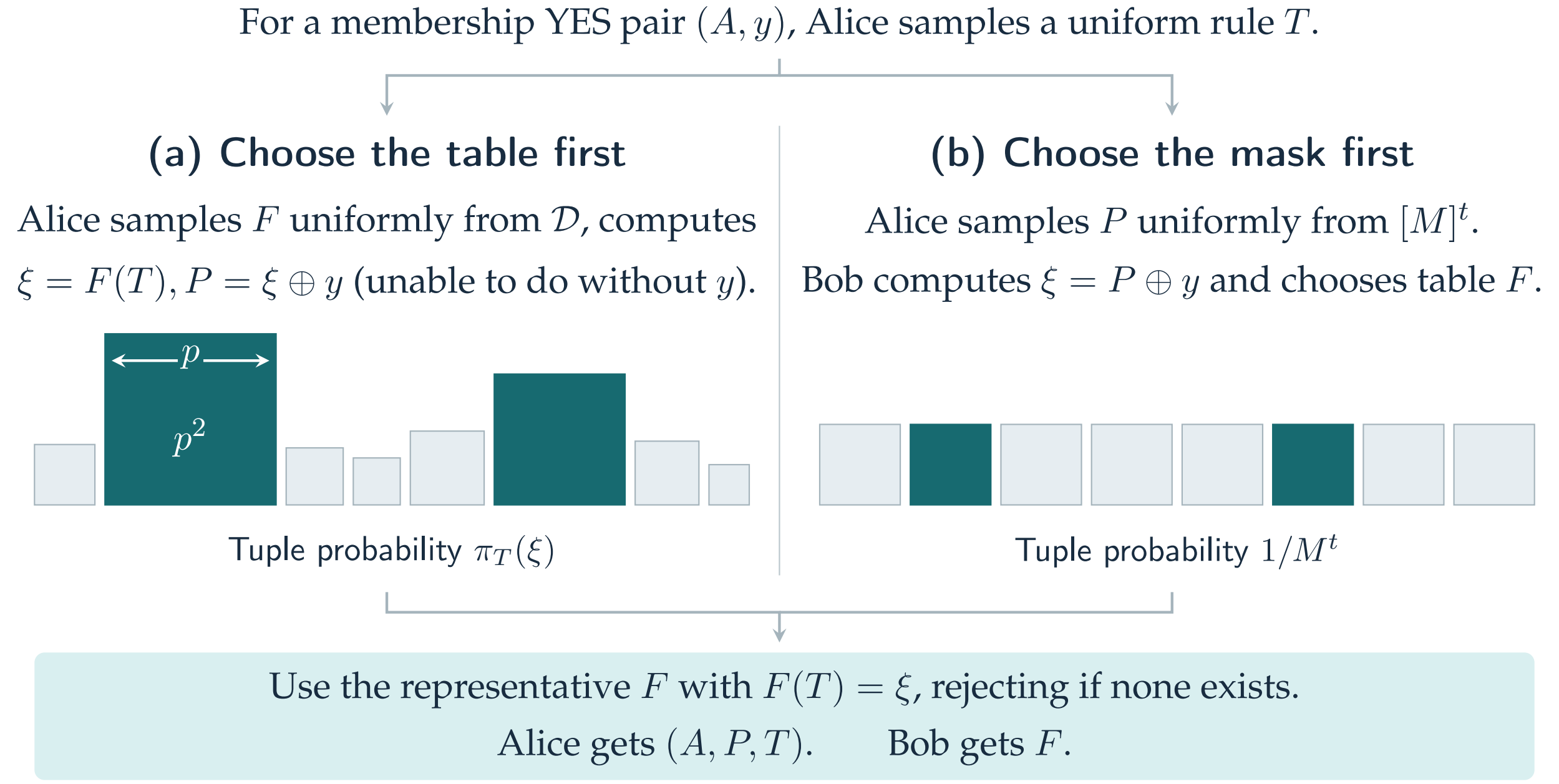

Sample $A$ uniformly from the allowed Boolean tables and sample $t$ distinct locations uniformly without replacement from the positions where $A$ is one. Keep them in order and call the resulting tuple $y$. To turn this YES pair $\brackets{A,y}$ into a YES input for the mixed problem, sample a uniform table $F$ and an independent uniform rule $T$, and set $P=F\brackets{T}\oplus y$ as \Cref{fig:overview-collision}(a). Applying the mask recovers $y$. But how can Alice compute this mask if she knows only $A$? We will reverse the construction. First we fix a public rule and mask. Then Bob fills in a compatible table using only $y$.

\emph{Make Bob's opening message predictable.}
In the simultaneous exchange, we could group Bob's tables without knowing the proof. Here we first fix the shared proof that certifies the largest fraction $\delta$ of the lifted YES inputs. By counting, $\delta$ is at least the reciprocal of the number of possible proofs, but it may still be exponentially small. Discarding even a small constant fraction of Bob's tables could therefore eliminate every YES input certified by the proof.

As before, we sample a list of random tapes. We keep tables for which the list accurately estimates acceptance for every choice of $\brackets{A,P,T}$ and group them by the list of opening messages Bob sends. We discard groups that are too small. By keeping the total discarded mass small compared with $\delta$, we find a large group $\mathcal D$ in which the fixed proof still certifies an $\Omega(\delta)$ fraction of the lifted YES inputs (\Cref{lem:rr-cell}). On each tape $j$, every table in $\mathcal D$ gives the same opening message $\lambda_j$. Alice can look it up for \emph{any} rule and mask.

\emph{How much of the useful sub-table survives?}
One column with many possible values used to suffice. Now we need to know which values the selected cells can take \emph{jointly}. Two cells could each take every possible value and yet always agree. How much do we lose by choosing the mask first, as in \Cref{fig:overview-collision}(b)?

\emph{Choose a table without knowing Alice's input.}
Fix a rule $T$ and a tuple $\xi$. There may be many tables $F\in\mathcal D$ with $F\brackets{T}=\xi$. Which one should Bob use? Give each candidate a score equal to the fraction of membership YES pairs $\brackets{A,y}$ that the fixed proof certifies when we use this table and set $P=\xi\oplus y$. Keep a table with the highest score as the representative of $\xi$. Since the score averages over the YES pairs, Bob can make this choice in advance, without knowing $A$. A tuple with no representative gets score zero.

In \Cref{fig:overview-collision}(a), replacing $F_0$ by its representative can only improve the average score, so the proof still succeeds with probability $\Omega(\delta)$. Given $A,y,T,\xi$, both experiments use the same mask $P=\xi\oplus y$ and the same representative. Thus the same set $G$ of tuples leads to success. Only the probability of each tuple changes, from $\pi_T(\xi)=\Pr_{F\in\mathcal D}[F(T)=\xi]$ in (a) to $1/M^t$ in (b).

A tuple drawn with probability $p$ occurs in two independent draws with probability $p^2$, the area of its square. By Cauchy--Schwarz, the square of the expected total width of the dark squares is at most their expected number times their expected total area. Including the light squares in the area bound gives
\[
    \underbrace{\Bigl(\mathbb E\sum_{\xi\in G}\pi_T(\xi)\Bigr)^2}_{\text{success in (a), squared}}
    \ \le\
    \underbrace{\frac{\mathbb E|G|}{M^t}\vphantom{\sum_{\xi\in G}}}_{\text{success in (b)}}
    \ \cdot\
    \underbrace{\frac{\mathbb E_T\sum_\xi\pi_T(\xi)^2}{1/M^t}\vphantom{\sum_{\xi\in G}}}_{\text{relative collision probability}}.
\]

The last factor compares two collision probabilities. The numerator $\mathbb E_T\sum_\xi\pi_T(\xi)^2$ is the probability that two independent uniform tables $F_0,F_1\in\mathcal D$ give $F_0(T)=F_1(T)$ under the same random rule. The denominator $1/M^t$ is the collision probability for uniform tuples. Since the selectors are independent, the fractions of matching cells multiply across rows. For unrestricted tables, each fraction concentrates sharply around its mean. With sufficiently long rows, exceptional pairs remain rare even after restricting both tables to $\mathcal D$ (\Cref{lem:rr-moment}).

\emph{Fix the mask and remove the message.}
The last factor is thus bounded by a constant, so (b) succeeds with probability $\Omega(\delta^2)$. Since (b) draws $T$ and $P$ independently of the membership input, averaging gives a single public choice $T^*,P^*$ that retains this much certified mass.

\begin{figure}[htbp]
    \centering
    \begingroup
    \definecolor{ntmInk}{HTML}{182C40}
    \definecolor{ntmTeal}{HTML}{176A70}
    \definecolor{ntmFill}{HTML}{D9EFF0}
    \definecolor{ntmRust}{HTML}{954014}
    \definecolor{ntmRule}{HTML}{A5B4BC}
    \resizebox{\linewidth}{!}{%
    \begin{tikzpicture}[x=1pt,y=-1pt,>=stealth,
        every node/.style={text=ntmInk,inner sep=0pt,font=\normalsize},
        heading/.style={anchor=west,font=\sffamily\bfseries\large},
        note/.style={font=\sffamily\small},
        party/.style={anchor=west,font=\sffamily\bfseries\large,text=ntmTeal}]
        \node[heading] at (0,8) {(a) Bob completes the table};
        \node at (100,34) {$\xi=P^*\oplus y$};
        \foreach \x in {12,56,100,144,188}
            \draw[ntmRule] (\x,50) -- (\x,122);
        \foreach \y in {50,74,98,122}
            \draw[ntmRule] (12,\y) -- (188,\y);
        \foreach \row/\col in {1/2,2/4,3/1} {
            \draw[ntmRust,line width=1.3pt,fill=ntmFill]
                ({12+44*(\col-1)},{50+24*(\row-1)}) rectangle ++(44,24);
            \node[text=ntmTeal] at ({44*\col-10},{38+24*\row}) {$\xi_{\row}$};
        }
        \foreach \row/\col in {1/1,1/3,1/4,2/1,2/2,2/3,3/2,3/3,3/4}
            \node[text=ntmRule!75!ntmInk] at ({44*\col-10},{38+24*\row}) {$\cdot$};
        \node[note] at (100,140) {Representative $F$ with $F\brackets{T^*}=\xi$};
        \draw[ntmRule!75] (212,0) -- (212,148);
        \node[heading] at (226,8) {(b) Only Alice sends a message};
        \node[party] at (229,43) {Alice};
        \node[anchor=west] at (279,34) {Uses $\brackets{A,P^*,T^*}$.};
        \node[anchor=west] at (279,51) {Looks up the opening $\lambda_j$.};
        \draw[ntmInk,very thick,->] (244,61) -- (244,112);
        \node[note,anchor=west] at (258,87) {Alice's reply to $\lambda_j$};
        \node[party] at (229,132) {Bob};
        \node[anchor=west] at (279,123) {Uses the representative $F$.};
        \node[anchor=west] at (279,140) {Runs the original decision rule.};
    \end{tikzpicture}}
    \endgroup
    \caption{The public rule $T^*$ fixes the outlined positions. Bob's input $y$ determines their contents. The dots are filled by the chosen representative. On public tape $j$, every representative gives the same opening $\lambda_j$, which Alice can look up locally.}
    \label{fig:overview-remove-opening}
\end{figure}
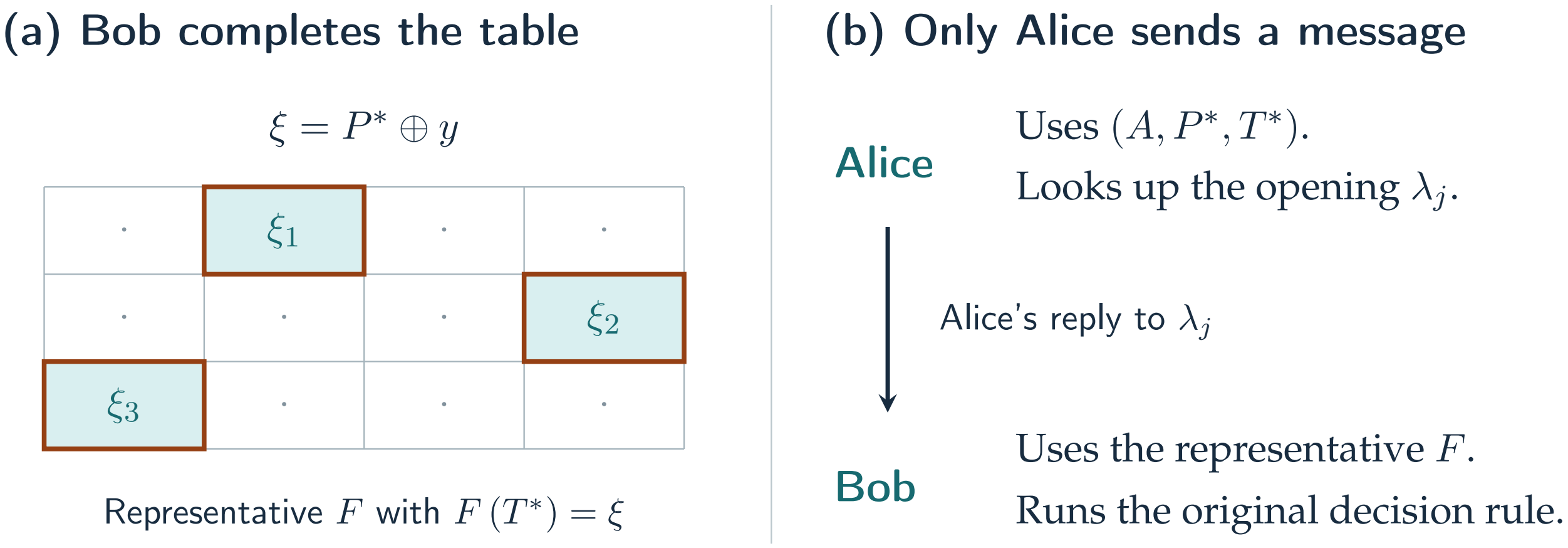

As illustrated in \Cref{fig:overview-remove-opening}, Bob looks up the representative for $\xi=P^*\oplus y$ and rejects if none exists. Otherwise $F\brackets{T^*}\oplus P^*=y$, so every NO input lifts to a NO input. The players publicly sample a tape $j$. Alice looks up $\lambda_j$ and sends her reply, and Bob applies his original decision rule. The tape approximation changes acceptance probabilities only slightly on the surviving certified YES inputs and on every NO input. We have removed Bob's opening message while preserving the gap needed for the one-way lower bound. This is the two-message case of \Cref{thm:rr-eliminate}.

\paragraph{Mixing the rule itself.}
Now we are going to recursively define the problem that gives us the $\mathsf{MA}^{\mathrm{cc}}$ hierarchy. Note that the message $\brackets{T_i,P_i}$ is itself one entry of a tuple. To hide it in a new table, give Alice tables $G_i$ and Bob new selectors and masks $\brackets{S_i,Q_i}$. Bob sends $\brackets{S_i,Q_i}$, Alice returns $\brackets{T_i,P_i}=G_i\brackets{S_i}\oplus Q_i$, and Bob computes $y_i$. There is one more response to encode. Alice used to decide whether $A\brackets{y_i}=1$, and her old input has been replaced by tables. Fortunately, when Bob sends $y_i$ he already knows the entire transcript on which that decision depends. He can include the selector and mask for the decision in the same message, and Alice decodes the bit locally.

In general, a row $\alpha=\brackets{i,a,\tau}$ specifies the public randomness, the round number, and the preceding transcript. If $Y$ starts the old sampler $S_k$, write $g_\alpha\brackets{y}$ for its response at that row on old input $y$, including its terminal decision when applicable. The other player $X$ sends the first selector and mask in a new opening message and attaches every later pair to an old message. Thus $S_{k+1}$ starts with $X$ and uses exactly one more message.

For the reduction, we embed the entire vector $g\brackets{y}$ in place of the tuple $y$. Player $Y$ chooses a representative satisfying
\[
	F_\alpha\brackets{T_\alpha^*}\oplus P_\alpha^*=g_\alpha\brackets{y}
	\qquad\text{for every response address }\alpha.
\]
The first decoded response agrees with the old one. After each matching prefix the two executions reach the same next address, so the next response agrees as well. This preserves the decision for every public index. If a representative is missing, $Y$ rejects locally when it decides, or signals rejection with one extra bit in the last message when $X$ decides.

\paragraph{From one removal to the hierarchy.}
Why can we keep removing messages? At level $k+1$, the table holder $Y$ is the hard starter. Once we remove $Y$'s opening message, it is $X$'s turn to speak. But $X$ is precisely the hard starter at level $k$, so we can apply the same argument again.

We build the YES distributions from the bottom up, starting with the membership problem and lifting one level at a time. The lower bound follows these distributions in reverse. We fix a single proof at level $r$ and remove the first $r-1$ messages one by one. We are left with the hard direction of membership. The holder of $A$ must send a single message before learning which locations the tuple holder will test.

\emph{How many YES inputs survive?}
Each removal changes the acceptance probabilities by a small additive error. We choose the accuracy of the tape approximation so that, after all the removals, a constant gap still separates the surviving certified YES inputs from every NO input.

The loss in certified mass looks more serious. If Merlin sends at most $w$ bits, then by counting we can fix a proof that certifies at least a $2^{-(w+1)}$ fraction of the YES inputs at level $r$. Each removal retains at least a constant times the square of the previous certified mass. But squaring a fraction only doubles the logarithm of its reciprocal. After $r-1$ removals, the surviving mass $\delta$ therefore satisfies
\[
    \log\brackets{1/\delta}=O_r\brackets{w+1}.
\]
Then we invoke a similar argument in~\cite{klauck2014resultsquantummessages} to show a contradiction and this mass suffices.

\emph{What if the last message is randomized or quantum?}
For a randomized classical message, we use the tape argument once more. There are at most $M^t$ tuples. By concentration, a union bound over these tuples, and averaging over the tables, we can fix a list of $O\brackets{t\log M}$ tapes that preserves the acceptance gap for every relevant tuple on at least half the tables. Two of these tables cannot give the same list of messages, since the tuple distinguishing them would then have the same acceptance probability on the list. Thus the entire list takes $\Omega(M)$ bits to describe. Dividing by the number of tapes gives the one-way lower bound
\[
    \Omega\brackets{\frac{M}{t\log M}}=\Omega\brackets{\frac{t^2}{\log t}},
\]
contradicting the assumed cost.

If the last message is quantum, what do we record for each classical tape? We use the conditional probability that the final measurement accepts. This is a number in $[0,1]$, so the same concentration argument applies when we remove the classical openings. The players leave their shared state untouched until the last turn. The Klauck--Podder simulation in \Cref{lem:ntm-kp} then lets us apply the deterministic packing argument to obtain the same one-way lower bound.

\emph{What if the other player starts?}
Take the AND of two level-$r$ copies with the roles exchanged. Suppose Alice speaks first. Fix the copy whose sampler starts with Alice to a public YES input. The answer now depends only on the copy whose sampler starts with Bob, and Alice is its hard starter. The same argument applies with the players interchanged. Thus $r$ messages cost $\Omega_r\brackets{t}$ for either prescribed first sender.

Why does just one more message suffice for \emph{both} copies? Run the two samplers on the same public index. Start the sampler whose first sender is prescribed, and start the other one turn later. Since the samplers start with opposite players and both alternate, the same player speaks in both whenever they overlap. That player can send the two messages together.

\begin{figure}[htbp]
    \centering
    \begingroup
    \definecolor{ntmInk}{HTML}{182C40}
    \definecolor{ntmTeal}{HTML}{176A70}
    \definecolor{ntmFill}{HTML}{D9EFF0}
    \definecolor{ntmRust}{HTML}{954014}
    \definecolor{ntmWarm}{HTML}{F9E4D5}
    \definecolor{ntmRule}{HTML}{A5B4BC}
    \resizebox{.98\linewidth}{!}{%
    \begin{tikzpicture}[x=1pt,y=-1pt,>=stealth,
        every node/.style={text=ntmInk,inner sep=0pt,font=\normalsize},
        rowname/.style={anchor=west,font=\sffamily\bfseries},
        speaker/.style={font=\sffamily\bfseries,text=ntmTeal}]
        \node[rowname] at (0,8) {Turn};
        \node[rowname] at (0,30) {Sender};
        \node[rowname] at (0,63) {Sampler 1};
        \node[rowname] at (0,94) {Sampler 2};
        \foreach \turn/\who in {1/Alice,2/Bob,3/Alice,4/Bob,5/Alice} {
            \begin{scope}[xshift={34pt+73pt*\turn}]
                \node at (0,8) {$\turn$};
                \node[speaker] at (0,30) {\who};
                \draw[ntmRule,rounded corners=3pt] (-30,47) rectangle (30,110);
                \draw[ntmRule] (-30,78.5) -- (30,78.5);
            \end{scope}
        }
        \foreach \i in {1,2,3,4} {
            \fill[ntmFill] ({6+73*\i},49) rectangle ++(56,27.5);
            \node at ({34+73*\i},63) {$u_{\i}$};
            \fill[ntmFill] ({79+73*\i},80.5) rectangle ++(56,27.5);
            \node at ({107+73*\i},94) {$v_{\i}$};
        }
        \node[text=ntmRule] at (107,94) {---};
        \fill[ntmWarm] (371,49) rectangle ++(56,27.5);
        \node[text=ntmRust] at (399,63) {$b_1$};
        \draw[ntmRust,thick,rounded corners=3pt] (369,47) rectangle (429,110);
        \draw[ntmRust,thick,->] (399,113) -- (399,130) -- (365,130);
        \node[anchor=east,font=\sffamily] at (357,130) {Bob outputs $b_1\wedge b_2$};
    \end{tikzpicture}}
    \endgroup
    \caption{Two four-message samplers in five turns. Each column is a single transmission. On turn two, for instance, Bob sends $u_2$ and $v_1$ together. After receiving $u_4$, Alice knows the first answer $b_1$. She sends it with $v_4$, which lets Bob compute the second answer $b_2$.}
    \label{fig:overview-staggered-samplers}
\end{figure}
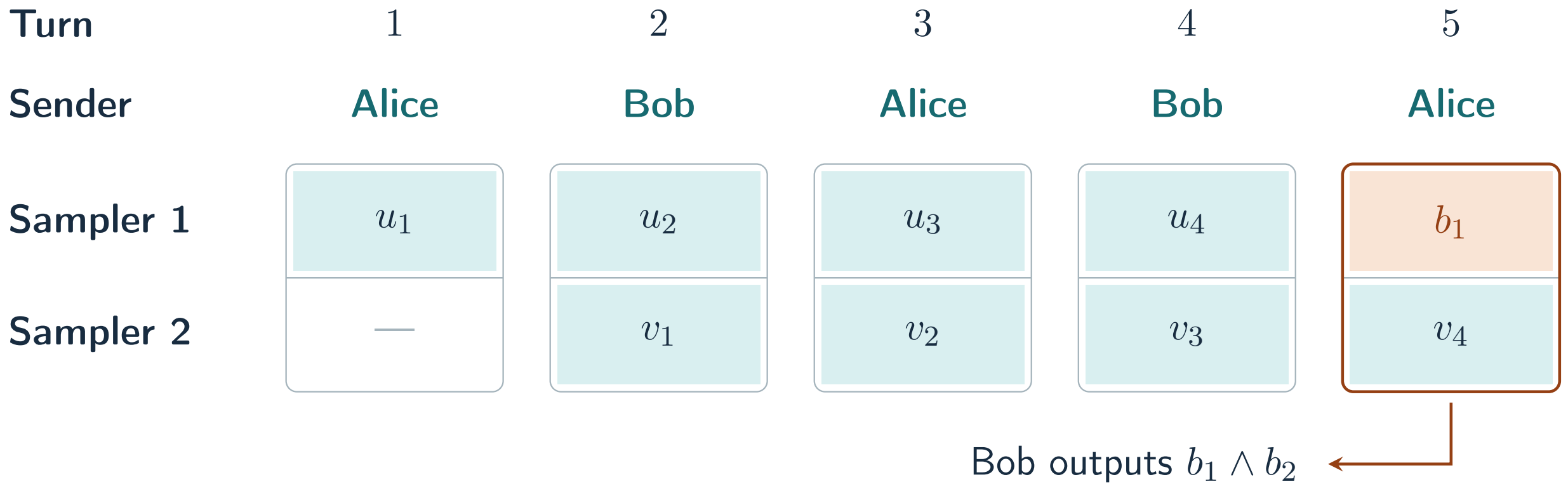

As shown in \Cref{fig:overview-staggered-samplers}, the player who receives the last message of the first sampler is about to send the last message of the second. Appending the first answer costs just one bit. The receiver computes the second answer and takes their AND. On a YES input both samplers accept with certainty. On a NO input at least one copy is a NO instance, so the AND can accept only if the sampler for that copy errs. This argument works even though the samplers share their random index. We obtain the $O_r\brackets{\log t}$ upper bound with $r+1$ messages, completing the separation in \Cref{thm:ma-both-hierarchies}.

\section{Preliminaries}\label{sec:preliminaries}

For a positive integer $m$, write $[m]=\set{1,\cdots,m}$. All logarithms are to base two unless denoted by $\ln$. A subscript $r$ in $O_r\brackets{\cdot}$ or $\Omega_r\brackets{\cdot}$ permits the implicit constant to depend on $r$.

\subsection{Communication model}

\begin{definition}[Two-party promise problem]\label{def:promise-problem}
	Let $\cal{X}$ and $\cal{Y}$ be finite sets of binary strings. A two-party promise problem is a partial function $f\colon\cal{X}\times\cal{Y}\rightharpoonup\bit$. Write $\mathsf{YES}=f^{-1}\brackets{1}$ and $\mathsf{NO}=f^{-1}\brackets{0}$. Alice receives $x\in\cal{X}$ and Bob receives $y\in\cal{Y}$. Correctness is required on $\dom\brackets{f}=\mathsf{YES}\cup\mathsf{NO}$. The total input length is $N=\abs{x}+\abs{y}$.
\end{definition}

\begin{definition}[Verifier messages]\label{def:verifier-messages}
	An $r$-message protocol permits at most $r$ alternating transmissions of binary strings between Alice and Bob. Each transmission in one direction counts as one message. The protocol fixes the first sender independently of the inputs, the proof, and the random coins. Local computation, storage, and the protocol description at each input size are free.
\end{definition}

\begin{definition}[Merlin--Arthur verification]\label{def:ma-verification}
	Merlin sees $\brackets{x,y}$ and supplies both players with the same proof $z\in\bit^{\le w}$, where $w$ is the maximum proof length. After Merlin chooses $z$, Alice and Bob draw public coins and independent private coins and execute an $r$-message protocol. For fixed $\brackets{x,y}$ and $z$, let $p_z\brackets{x,y}$ be the probability, over the verifier coins, that the player who receives the last message accepts. The verifier must satisfy
	\begin{align*}
		\brackets{x,y}\in\mathsf{YES} &\implies \exists z\in\bit^{\le w}\quad p_z\brackets{x,y}\ge 2/3 &&\text{(completeness)},\\
		\brackets{x,y}\in\mathsf{NO} &\implies \forall z\in\bit^{\le w}\quad p_z\brackets{x,y}\le 1/3 &&\text{(soundness)}.
	\end{align*}
\end{definition}

\begin{definition}[Communication cost]\label{def:protocol-cost}
	The total cost of an MA protocol is $w+c$, where $c$ is the maximum number of verifier bits exchanged over all promised inputs, allowed proofs, and coin outcomes. The proof is charged once and uses no verifier message. Write $\mathsf{MA}_r\brackets{f}$ for the minimum total cost of an $r$-message MA protocol for $f$. Write $\mathsf{R}_r\brackets{f}$ for the minimum worst-case communication of a public-coin $r$-message protocol for $f$ with no proof and error at most $1/3$ on each promised input. The classes $\mathsf{MA}^{\mathrm{cc}}_r$ and $\mathsf{BPP}^{\mathrm{cc}}_r$ consist of problem families for which the respective costs are bounded by a fixed polynomial in $\log\brackets{2+N}$.
\end{definition}

\begin{definition}[Certified sets and certified mass]
	\label{def:certified-mass}
	Fix a verifier, a proof $z$, and a threshold $a\in[0,1]$. We say that $z$ \emph{certifies} a set $E\subseteq\mathsf{YES}$ \emph{at threshold $a$} if $p_z\brackets{x,y}\ge a$ for every $\brackets{x,y}\in E$. The largest set certified by $z$ at threshold $a$ is
	\[
		E_z\brackets{a}=\set{\brackets{x,y}\in\mathsf{YES}\mid p_z\brackets{x,y}\ge a}.
	\]
	For a distribution $\mu$ supported on $\mathsf{YES}$, the \emph{certified mass} of $z$ at threshold $a$ is
	\[
		\mu\brackets{E_z\brackets{a}}=\probs{\brackets{x,y}\sim\mu}{p_z\brackets{x,y}\ge a}.
	\]
\end{definition}

\subsection{Probability inequalities}\label{subsec:probability-inequalities}

\begin{lemma}[Union bound and conditioning]\label{lem:union-conditioning}
	For events $A_1,\cdots,A_k$ on a common probability space, $\prob{\bigcup_{i=1}^k A_i}\le\sum_{i=1}^k\prob{A_i}$. For any events $A,D$ with $\prob{D}>0$, $\prob{A\mid D}\le\prob{A}/\prob{D}$. Both bounds hold for dependent events.
\end{lemma}

\begin{lemma}[Markov and Chebyshev]\label{lem:markov-chebyshev}
	If $X\ge0$ has finite expectation, then for every $b>0$,
	\[
		\prob{X\ge b}\le \frac{\expect{X}}{b}.
	\]
	Consequently, if $Y$ has finite variance, then for every $b>0$,
	\[
		\prob{\abs{Y-\expect{Y}}\ge b} \le \frac{\operatorname{Var}\brackets{Y}}{b^2}.
	\]
\end{lemma}

\begin{lemma}[Hoeffding's inequality]\label{lem:hoeffding}
	Let $X_1,\cdots,X_m$ be independent random variables in $[0,1]$ and put $\overline X=m^{-1}\sum_{i=1}^m X_i$. For every $\eta>0$,
	\[
		\prob{\abs{\overline X-\expect{\overline X}}\ge\eta} \le 2\exp\brackets{-2m\eta^2}.
	\]
\end{lemma}

\begin{lemma}[Multiplicative Chernoff bound]\label{lem:chernoff}
	Let $J=\sum_{i=1}^m I_i$ for independent Bernoulli random variables $I_i$, and let $\nu=\expect{J}>0$. For $0<u\le1$,
	\[
		\prob{J\ge\brackets{1+u}\nu}\le\exp\brackets{-\nu u^2/3}.
	\]
\end{lemma}

\begin{lemma}[Moment transfer by H\"older's inequality]\label{lem:moment-transfer}
	Let $\Lambda\ge0$ and $0\le S\le1$ be random variables on a common probability space. If $p>1$ and $\expect{\Lambda^p}<\infty$, then
	\[
		\expect{\Lambda S} \le \brackets{\expect{\Lambda^p}}^{1/p} \brackets{\expect{S}}^{1-1/p}.
	\]
	In particular, $\brackets{\expect{\Lambda S}}^2 \le \expect{\Lambda^2}\,\expect{S}$ when $p=2$.
\end{lemma}
\begin{proof}
	Let $q=p/\brackets{p-1}$. H\"older's inequality bounds $\expect{\Lambda S}$ by $\brackets{\expect{\Lambda^p}}^{1/p}\brackets{\expect{S^q}}^{1/q}$. Since $S^q\le S$, the claim follows. For $p=2$ this is the Cauchy--Schwarz inequality applied to $\Lambda$ and $S$.
\end{proof}
\section{Nested Table Mixing}
\label{sec:nested-table-mixing}

We start from our Level~$1$ problem which is a membership problem. Below we use the first two levels as an example for later levels.

\subsection{The first two levels}

\begingroup
\definecolor{ntmink}{HTML}{23394A}
\definecolor{ntmline}{HTML}{79909D}
\definecolor{ntmblue}{HTML}{1D6770}
\definecolor{ntmfill}{HTML}{D9EFF0}
\tikzset{
	ntm diagram/.style={x=1cm,y=1cm,font=\small,text=ntmink},
	ntm title/.style={anchor=west,font=\sffamily\bfseries\small},
	ntm note/.style={font=\sffamily\footnotesize},
	ntm edge/.style={draw=ntmline,line width=.45pt},
	ntm selected/.style={draw=ntmblue,fill=ntmfill,line width=1.15pt}
}
\newcommand{\ntmarray}[2]{%
	\foreach \entry [count=\col from 0] in {#2}{%
		\ifnum\col=2
			\path[ntm selected] (\col*#1,0) rectangle ++(#1,.56);
		\else
			\draw[ntm edge] (\col*#1,0) rectangle ++(#1,.56);
		\fi
		\node at ({(\col+.5)*#1},.28) {$\entry$};
	}%
}

\paragraph{Level 1. Membership.}
Fix a power of two $t\ge4$ and put $M=t^3$.
\begin{itemize}
    \item Alice holds an ordered tuple $\brackets{y_1,\cdots,y_t}$ of distinct elements of $[M]$.
    \item Bob holds a set $A\subseteq[M]$ of size $M/16$.
\end{itemize}
The input is YES if every $y_i$ belongs to $A$, and NO if at most $t/3$ of the $y_i$ belong to $A$. To test one coordinate, the players draw a uniform public index $i\in[t]$. Alice sends $y_i$ in $\log M$ bits, and Bob accepts exactly when $y_i\in A$. \Cref{fig:ntm-level-one-arrays} shows the two array locations involved in this test. The acceptance probability is the fraction of tuple entries in $A$.

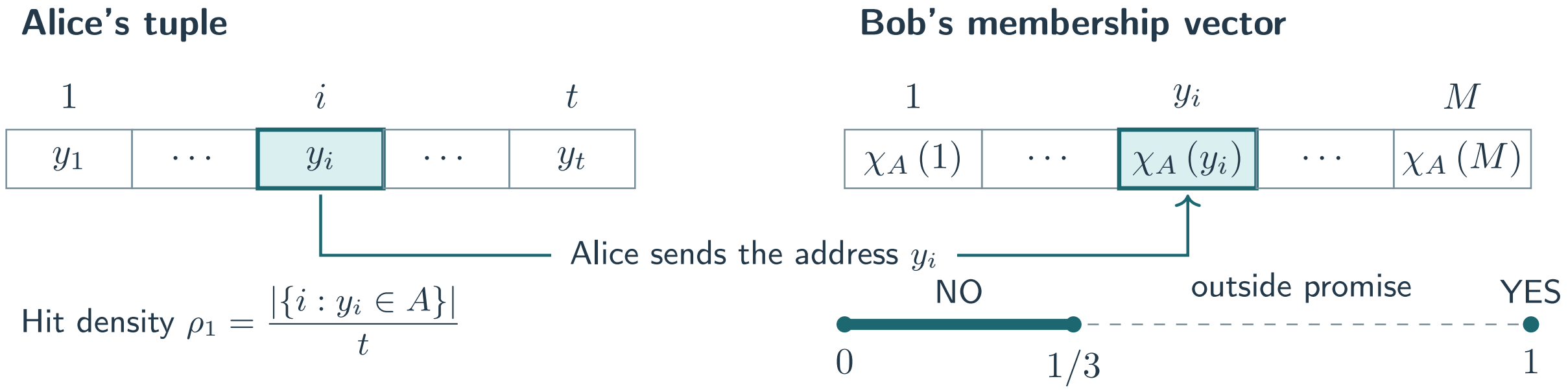
\begin{figure}[H]
	\centering
	\resizebox{0.97\linewidth}{!}{%
		\begin{tikzpicture}[ntm diagram]
			\node[ntm title] at (0,1.56) {Alice's tuple};
			\node[ntm title] at (8,1.56) {Bob's membership vector};
			\begin{scope}
				\ntmarray{1.20}{y_1,\cdots,y_i,\cdots,y_t}
				\foreach \col/\idx in {0/1,2/i,4/t}
					\node at ({(\col+.5)*1.20},.88) {$\idx$};
			\end{scope}
			\begin{scope}[shift={(8,0)}]
				\ntmarray{1.31}{\chi_A\brackets{1},\cdots,\chi_A\brackets{y_i},\cdots,\chi_A\brackets{M}}
				\foreach \col/\idx in {0/1,2/y_i,4/M}
					\node at ({(\col+.5)*1.31},.88) {$\idx$};
			\end{scope}
			\draw[->,draw=ntmblue,thick] (3,-.06) -- (3,-.64) --
				node[midway,fill=white,inner xsep=5pt,ntm note]
					{Alice sends the address $y_i$} (11.275,-.64) -- (11.275,-.06);
			\node[ntm note,anchor=west] at (0,-1.26)
				{Hit density $\displaystyle\rho_1=\frac{\abs{\set{i:y_i\in A}}}{t}$};
			\begin{scope}[shift={(8,-1.3)}]
				\draw[ntm edge,dashed] (0,0)--(6.55,0);
				\draw[draw=ntmblue,line width=3pt] (0,0)--(2.1833,0);
				\foreach \pos/\val in {0/0,2.1833/{1/3},6.55/1}{
					\fill[ntmblue] (\pos,0) circle (2.2pt);
					\node[below=3pt] at (\pos,0) {$\val$};
				}
				\node[ntm note,above=2pt] at (1.09,0) {NO};
				\node[ntm note,above=2pt] at (4.36,0) {outside promise};
				\node[ntm note,above=2pt] at (6.55,0) {YES};
			\end{scope}
		\end{tikzpicture}}
	\caption{Level~1. The highlighted tuple entry supplies the address of Bob's read. Here $\chi_A$ is the indicator of $A$. Bob's vector has density $\abs{A}/M=1/16$ over the universe. The promise concerns the hit density $\rho_1$ over the $t$ tuple positions.}
	\label{fig:ntm-level-one-arrays}
\end{figure}
\paragraph{Level 2. Membership after a table lookup.}
Let $U$ be the public table size. Identify $[M]$ with the binary messages of length $\ell=\log M$.
\begin{itemize}
    \item Alice holds a table $F_i\colon[U]\to\bit^{\ell}$ for every $i\in[t]$.
    \item Bob holds the set $A$, a selector $T_i\in[U]$ for every $i\in[t]$, and a mask $P_i\in\bit^{\ell}$ for $i\in[t]$.
\end{itemize}
The value $y_i$ at coordinate $i$ is
\[
	y_i=F_i\brackets{T_i}\oplus P_i,
\]
where $\oplus$ denotes bitwise exclusive-or. The decoded values may repeat. The input is YES if $y_i\in A$ for every $i$, and NO if $\abs{\set{i\in[t]:y_i\in A}}\le t/3$.

On a uniform public index $i$, Bob sends $\brackets{T_i,P_i}$ to Alice. She reads the selected entry, applies the mask, and sends $y_i$ to Bob, who tests membership in $A$, as shown in \Cref{fig:ntm-level-two-arrays}. Thus the level-two sampler starts with Bob and uses two messages. Its acceptance probability is again the fraction of coordinates whose values belong to $A$.

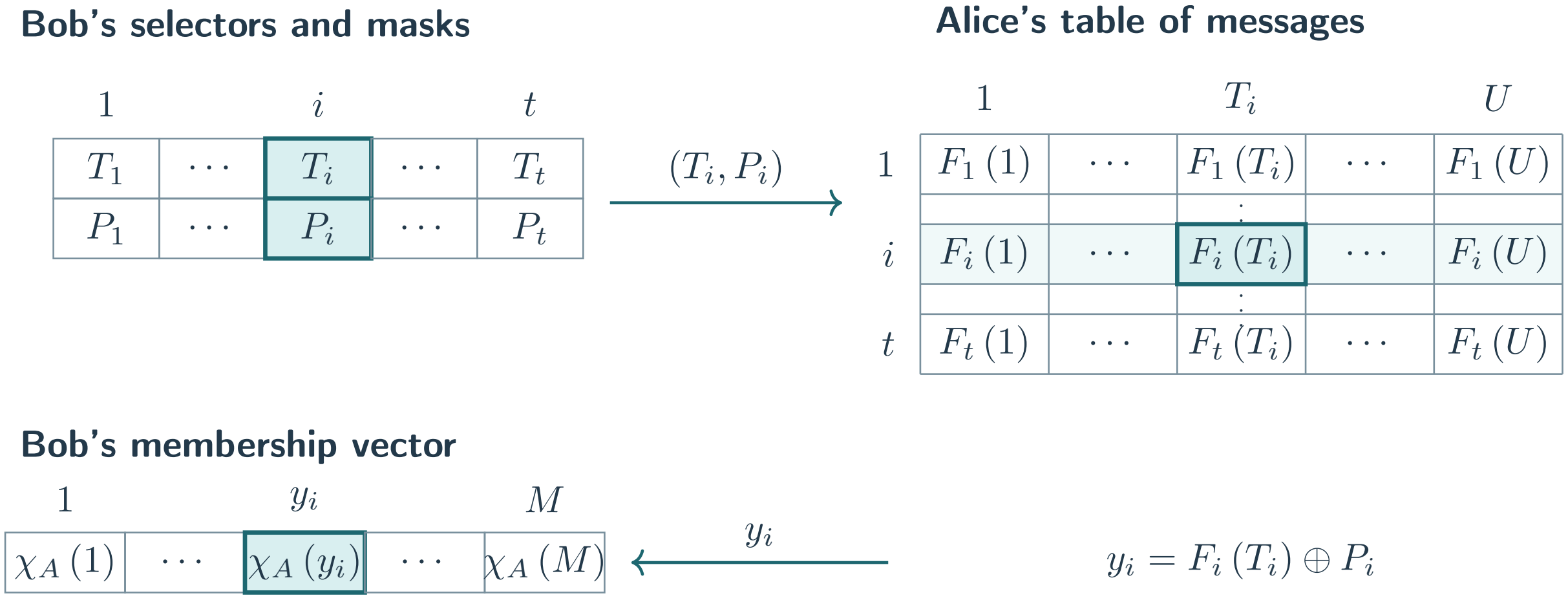
\begin{figure}[H]
	\centering
	\resizebox{0.97\linewidth}{!}{%
		\begin{tikzpicture}[ntm diagram]
			\node[ntm title] at (0,3.52) {Bob's selectors and masks};
			\node[ntm title] at (8.55,3.52) {Alice's table of messages};
			\begin{scope}[shift={(.45,1.88)}]
				\ntmarray{.99}{T_1,\cdots,T_i,\cdots,T_t}
				\foreach \col/\idx in {0/1,2/i,4/t}
					\node at ({(\col+.5)*.99},.88) {$\idx$};
			\end{scope}
			\begin{scope}[shift={(.45,1.32)}]
				\ntmarray{.99}{P_1,\cdots,P_i,\cdots,P_t}
			\end{scope}
			\begin{scope}[shift={(8.55,.24)}]
				\foreach \col/\idx in {0/1,2/{T_i},4/U}
					\node at ({(\col+.5)*1.20},2.58) {$\idx$};
				\foreach \height/\idx in {1.96/1,1.12/i,.28/t}
					\node[anchor=east] at (-.10,\height) {$\idx$};
				\fill[ntmfill!40] (0,.84) rectangle (6,1.40);
				\foreach \line in {0,1.20,2.40,3.60,4.80,6}
					\draw[ntm edge] (\line,0)--(\line,2.24);
				\foreach \line in {0,.56,.84,1.40,1.68,2.24}
					\draw[ntm edge] (0,\line)--(6,\line);
				\foreach \height in {.70,1.54}
					\node[inner sep=0pt,font=\tiny] at (3,\height) {$\vdots$};
				\foreach \height/\idx in {1.96/1,1.12/i,.28/t}{
					\node at (.6,\height) {$F_{\idx}\brackets{1}$};
					\node at (1.8,\height) {$\cdots$};
					\node at (4.2,\height) {$\cdots$};
					\node at (5.4,\height) {$F_{\idx}\brackets{U}$};
				}
				\node at (3,1.96) {$F_1\brackets{T_i}$};
				\node at (3,.28) {$F_t\brackets{T_i}$};
				\path[ntm selected] (2.4,.84) rectangle (3.6,1.40);
				\node at (3,1.12) {$F_i\brackets{T_i}$};
			\end{scope}
			\draw[->,draw=ntmblue,thick] (5.65,1.84)--(7.82,1.84)
				node[midway,above] {$\brackets{T_i,P_i}$};
			\node[ntm title] at (0,-.44) {Bob's membership vector};
			\begin{scope}[shift={(0,-1.8)}]
				\ntmarray{1.12}{\chi_A\brackets{1},\cdots,\chi_A\brackets{y_i},\cdots,\chi_A\brackets{M}}
				\foreach \col/\idx in {0/1,2/y_i,4/M}
					\node at ({(\col+.5)*1.12},.87) {$\idx$};
			\end{scope}
			\node at (11.55,-1.50) {$y_i=F_i\brackets{T_i}\oplus P_i$};
			\draw[<-,draw=ntmblue,thick] (5.85,-1.52)--(8.25,-1.52)
				node[midway,above] {$y_i$};\
		\end{tikzpicture}}
	\caption{Level~2. The public index $i$ selects a row, and Bob's selector $T_i$ identifies one cell in that row. Across all indices, exactly $t$ of Alice's $tU$ cells are designated, a fraction $1/U$. The sampler reads one of them. Its acceptance probability is the hit density $\rho_2=\abs{\set{i:y_i\in A}}/t$.}
	\label{fig:ntm-level-two-arrays}
\end{figure}
\endgroup

\subsection{Recursive definition}
Each successive level encodes the preceding starting player's responses in tables. For example, in level $3$, every $T_i,P_i$, as well as its final decision bit on whether $y_i\in A$ are embedded in a table just as what we did to $y_i$ from level $1$ to level $2$. Selectors and masks for $T_i,P_i$ are given to the opposite party, which is Alice. By previous examples, we can conclude that level $k$ has a natural sampling protocol with $k$ messages with the first message sent by the top-level selector holder.
\begin{definition}[Nested Table Mixing]
	\label{def:nested-table-mixing}
	Fix a power of two $t\ge4$, put $M=t^3$, and identify $[M]$ with $\bit^{\ell}$ by a fixed bijection, where $\ell=\log M$. We define the oriented block $\mathsf{NTM}_{k,t}$ together with its sampler $S_k$. On a fixed public index $i$, the sampler is deterministic and has output bit $d_k\brackets{i}$. At every level the promise is
	\[
		\mathsf{NTM}_{k,t} = \begin{cases} 1 & \text{if }\sum_{i=1}^{t}d_k\brackets{i}=t,\\ 0 & \text{if }\sum_{i=1}^{t}d_k\brackets{i}\le t/3,\\ \text{undefined} & \text{otherwise.} \end{cases}
	\]

	\paragraph{Base case.} Alice holds an ordered tuple $y=\brackets{y_1,\cdots,y_t}$ of distinct elements of $[M]$. Bob holds the indicator vector of a set $A\subseteq[M]$ of size $M/16$. In $S_1$, Alice sends $y_i$ to Bob, who outputs $d_1\brackets{i}=\mathbf{1}\set{y_i\in A}$.

	\paragraph{Inductive step.} \Cref{fig:ntm-induction} gives an example on the induction. Let $Y$ be the first sender of $S_k$ and $X$ the other player. An address $\alpha=\brackets{i,a,\tau}$ specifies the public index, a turn $a$ at which $Y$ sends a message, and the transcript prefix $\tau$ preceding that turn. If $Y$ makes the final decision, include its output as an additional one-bit response at the full transcript. For each public index $i$ and each turn $a$ at which $Y$ sends, include an address $\alpha=\brackets{i,a,\tau}$ for every sequence $\tau=\brackets{m_1,\cdots,m_{a-1}}$ in which each $m_j$ has the prescribed message length for turn $j$, whether or not any input to $S_k$ produces that sequence. In other words, an address $\brackets{i,a,\tau}$ describes the scenario where:
    \begin{itemize}
        \item The public index selected is $i$.
        \item Now is the $a$-th message and it is $Y$ speaking ($a=1,3,5\cdots$).
        \item Previous messages are $m_1,\cdots,m_{a-1}$.
    \end{itemize}
    The sampler's local rules are defined on all such prefixes, using a fixed default message wherever a rule was unspecified. Let $\ell_\alpha$ be the length of the response at address $\alpha$.

	At level $k+1$, $X$ holds its old input $x$ and receives, for every address $\alpha$, a selector $T_\alpha\in[U]$ and a mask $P_\alpha\in\bit^{\ell_\alpha}$. Player $Y$ receives the explicit tables $F_\alpha\colon[U]\to\bit^{\ell_\alpha}$ in place of its old input. To define $d_{k+1}\brackets{i}$, execute $X$'s old rules and use
	\[
		F_\alpha\brackets{T_\alpha}\oplus P_\alpha
	\]
	as $Y$'s response at each address reached. This includes $Y$'s terminal decision when applicable. The preceding transcript determines each next address. The definition allows every choice of tables, selectors and masks, including choices whose decoded responses cannot arise from a single old input of $Y$.

	\paragraph{Sampler for the next lift.} In $S_{k+1}$, once the uniform public index is sampled, $X$ first sends the selector and mask for $Y$'s initial message. Player $Y$ returns that decoded message. At each subsequent old turn of $X$, player $X$ sends its old message together with the selector and mask for $Y$'s next response, if any. The old message determines the extended prefix, so both players know the next address. Player $Y$ sends each decoded message and outputs a decoded terminal bit locally when it is the final receiver. If $X$ is the final receiver, it uses its old decision rule.

	\paragraph{Table length.} Write $h$ for the number of addresses, $H=\max_\alpha 2^{\ell_\alpha}$, $N_k$ for the combined explicit input length, and $b_k$ for the total number of bits sent by $S_k$. The length used for this lift is
	\[
		p=\brackets{k+1}^2,\qquad V=2+t+\brackets{k-1}+N_k+h+H+2^{b_k+1}, \qquad U=2^{\lceil12p\log V\rceil}.
	\]
	These parameters are determined by $S_k$ before either input is chosen. 
\end{definition}
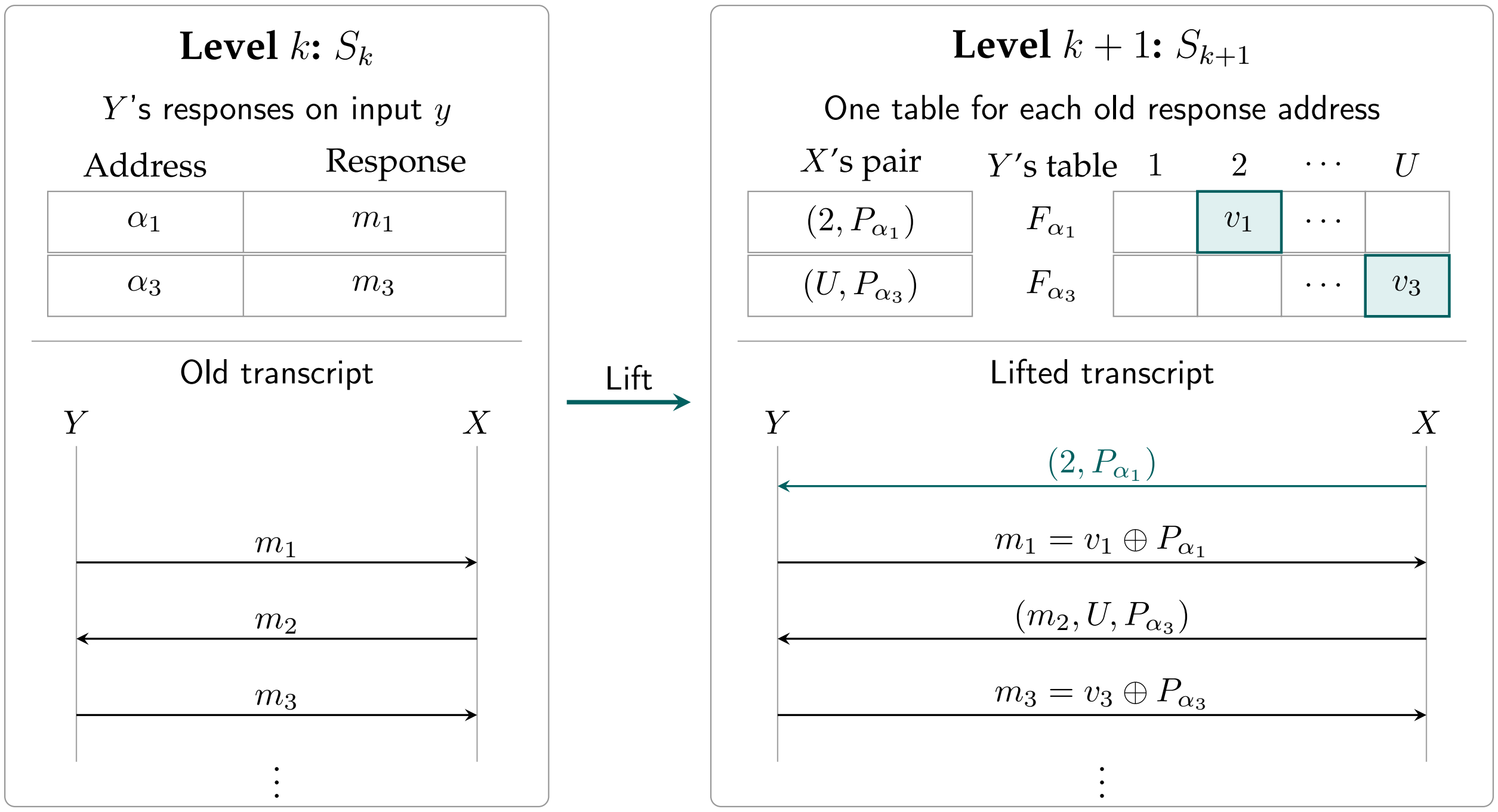
\begin{figure}[htbp]
	\centering
	\resizebox{\linewidth}{!}{%
		\begin{tikzpicture}[x=1cm,y=1cm,font=\small,inner sep=1.3pt,
			title/.style={font=\large\bfseries},
			subtitle/.style={font=\sffamily\small},
			cell/.style={draw=black!40,thin},
			used/.style={draw=teal!75!black,fill=teal!12,thick},
			lane/.style={draw=black!35,thin},
			msg/.style={->,>=stealth,semithick},
			word/.style={midway,above,font=\small}]
			\draw[cell,rounded corners=3pt] (0,0) rectangle (5.7,8.4);
			\draw[cell,rounded corners=3pt] (7.4,0) rectangle (15.6,8.4);
			\node[title] at (2.85,7.96) {Level \(k\): \(S_k\)};
			\node[title] at (11.5,7.96) {Level \(k+1\): \(S_{k+1}\)};
			\draw[->,>=stealth,line width=1.3pt,teal!75!black] (5.89,4.24) -- (7.19,4.24);
			\node[above,subtitle] at (6.54,4.32) {Lift};

			\node[subtitle] at (2.85,7.30) {\(Y\)'s responses on input \(y\)};
			\node[subtitle] at (11.5,7.30) {One table for each old response address};
			\node at (1.47,6.73) {Address};
			\node at (4.10,6.73) {Response};
			\foreach \cy/\addr/\index in {6.13/\alpha_1/1,5.46/\alpha_3/3}{
				\draw[cell] (.45,\cy-.32) rectangle (5.25,\cy+.32);
				\draw[cell] (2.50,\cy-.32) -- (2.50,\cy+.32);
				\node at (1.47,\cy) {\(\addr\)};
				\node at (3.87,\cy) {\(m_{\index}\)};
			}
			\node at (8.97,6.73) {\(X\)'s pair};
			\node at (10.98,6.73) {\(Y\)'s table};
			\node at (12.06,6.73) {\(1\)};
			\node at (12.94,6.73) {\(2\)};
			\node at (13.82,6.73) {\(\cdots\)};
			\node at (14.70,6.73) {\(U\)};
			\foreach \cy/\idx/\sel/\column in {6.13/1/2/12.94,5.46/3/U/14.70}{
				\draw[cell] (7.79,\cy-.32) rectangle (10.14,\cy+.32);
				\node at (8.97,\cy) {\(\brackets{\sel,P_{\alpha_{\idx}}}\)};
				\node at (10.98,\cy) {\(F_{\alpha_{\idx}}\)};
				\foreach \cx in {12.06,12.94,13.82,14.70}{
					\draw[cell] (\cx-.44,\cy-.32) rectangle (\cx+.44,\cy+.32);
				}
				\node at (13.82,\cy) {\(\cdots\)};
				\draw[used] (\column-.44,\cy-.32) rectangle (\column+.44,\cy+.32);
				\node at (\column,\cy) {\(v_{\idx}\)};
			}
			\draw[lane] (.28,4.88) -- (5.42,4.88);
			\draw[lane] (7.68,4.88) -- (15.32,4.88);
			\node[subtitle] at (2.85,4.53) {Old transcript};
			\node[subtitle] at (11.50,4.53) {Lifted transcript};
			\foreach \cx/\who in {.75/Y,4.95/X,8.10/Y,14.90/X}{
				\node at (\cx,4.03) {\(\who\)};
				\draw[lane] (\cx,3.78) -- (\cx,.47);
			}
			\draw[msg,teal!75!black] (14.90,3.36) -- node[word] {\(\brackets{2,P_{\alpha_1}}\)} (8.10,3.36);
			\draw[msg] (.75,2.56) -- node[word] {\(m_1\)} (4.95,2.56);
			\draw[msg] (8.10,2.56) -- node[word] {\(m_1=v_1\oplus P_{\alpha_1}\)} (14.90,2.56);
			\draw[msg] (4.95,1.76) -- node[word] {\(m_2\)} (.75,1.76);
			\draw[msg] (14.90,1.76) -- node[word] {\(\brackets{m_2,U,P_{\alpha_3}}\)} (8.10,1.76);
			\draw[msg] (.75,.96) -- node[word] {\(m_3\)} (4.95,.96);
			\draw[msg] (8.10,.96) -- node[word] {\(m_3=v_3\oplus P_{\alpha_3}\)} (14.90,.96);
			\node at (2.85,.36) {\(\vdots\)};
			\node at (11.50,.36) {\(\vdots\)};
		\end{tikzpicture}%
	}
	\caption{Lifting $S_k$ to $S_{k+1}$ at a fixed public index $i$. The first three old messages are shown for $k\ge3$. The first address is $\alpha_1=\brackets{i,1,\emptyset}$, and the prefix $\brackets{m_1,m_2}$ determines $\alpha_3=\brackets{i,3,\brackets{m_1,m_2}}$. The shaded cells show $v_1=F_{\alpha_1}\brackets{2}$ and $v_3=F_{\alpha_3}\brackets{U}$ for the illustrated selector choices. $X$ sends the first selector and mask in a new opening message. It sends the next pair together with $m_2$, so the lift adds only one transmission. If an old response is $Y$'s terminal output, $Y$ decodes that bit locally.}
	\label{fig:ntm-induction}
\end{figure}
\begin{lemma}[Sampling protocol]
	\label{lem:ntm-sampler}
	For each fixed $k\ge1$, $S_k$ uses $k$ alternating messages and $O_k\brackets{\log t}$ bits, and $N_k=t^{O_k\brackets{1}}$. With $i$ uniform on $[t]$, it accepts every YES input with probability one and each NO input with probability at most $1/3$.
\end{lemma}
\begin{proof}
	A lift forwards every old message once and adds one initial transmission from the opposite player. The base costs are $b_1=\log M$ and $N_1=M+t\log M$. At a lift, $h\le t\brackets{k+1}2^{b_k+1}$ and $H\le 2^{b_k+1}$. If $b_k=O_k\brackets{\log t}$ and $N_k=t^{O_k\brackets{1}}$, then $U$ is polynomial in $t$ for fixed $k$. The new explicit tables, selectors and masks have total length $h\log U+\brackets{U+1}\sum_\alpha\ell_\alpha$. Each of at most $k+1$ selector--mask pairs adds $O_k\brackets{\log t}$ transmitted bits. This proves the size bounds by induction. Acceptance has probability $t^{-1}\sum_i d_k\brackets{i}$, which gives the two guarantees.
\end{proof}

For the hierarchy with either prescribed first sender, use two oriented blocks. On the product of their promises, define $P_{k,t}\brackets{u,v}=\mathsf{NTM}_{k,t}\brackets{u}\wedge \mathsf{NTM}^{\mathsf{swap}}_{k,t}\brackets{v}$, where the second copy exchanges the players' input roles.

\subsection{The level-one core}

Suppose now we are in level $1$ but in the reverse direction: Bob holds $A$ and must speak before receiving any information about $y$. Let $\mu$ draw $A$ uniformly among the $d=M/16$ element subsets of $[M]$ and then draw $y$ uniformly among the ordered distinct $t$-tuples in $A$. If a fixed proof $z$ certifies $E$ at threshold $a$ in the sense of \Cref{def:certified-mass}, then the verifier with $z$ fixed accepts each input in $E$ with probability at least $a$. If the soundness bound is $b<a$, this same verifier accepts each original NO input with probability at most $b$. Let $f_E$ be a function that equals $1$ on $E$, equals $0$ on every original NO input, and is undefined elsewhere. The verifier distinguishes the two cases of $f_E$ with acceptance gap at least $a-b$, even when $\mu\brackets{E}$ is small. The following arguments have similar ideas which appears in \cite{klauck2014resultsquantummessages}.

\begin{lemma}[Deterministic separation of sender inputs]
	\label{lem:ntm-packing}
	Let $\delta>0$ satisfy $\mu\brackets{E}\ge\delta$ and $\log\brackets{2/\delta}\le t/16$. For all sufficiently large $t$, there is a family $\cal{P}$ of $2^{\Omega\brackets{M}}$ sets such that any distinct $A,A'\in\cal{P}$ have a common receiver tuple $y$ with $\brackets{A,y}\in E$ and $\brackets{A',y}$ a NO input. In particular, $D^{B\to A}\brackets{f_E}=\Omega\brackets{M}$, where $D$ is deterministic one-way communication with the receiver deciding.
\end{lemma}
\begin{proof}
	Call $A$ rich if $\probs{y\sim\mu\brackets{\cdot\mid A}}{\brackets{A,y}\in E}\ge\delta/2$. By averaging, at least a $\delta/2$ fraction of the $d$-sets are rich. For fixed $A$ and a uniform $d$-set $A'$, let $Z=\abs{A\cap A'}$. Any specified $j$-subset of $A$ lies in $A'$ with probability at most $\brackets{d/M}^j$. Counting subsets of $A\cap A'$ and applying Markov's inequality gives
	\[
		\expect{2^Z}\le\brackets{1+d/M}^d=\brackets{17/16}^d,\qquad \prob{Z>d/8}\le 2^{-\gamma d},\quad \gamma=1/8-\log\brackets{17/16}>0.
	\]
	Start from an empty family of $A$. Each time greedily choose a rich set, add it to the family, and delete all remaining rich sets meeting it in more than $d/8$ elements. Each choice deletes at most a $2^{-\gamma d}$ fraction of all $d$-sets, including the chosen set. The resulting family $\cal{P}$ has size at least $\brackets{\delta/2}2^{\gamma d} =2^{\Omega\brackets{M}}$ and pairwise intersections of size at most $d/8$.
    
    Fix distinct $A,A'\in\cal{P}$. Draw $y=\brackets{y_1,\cdots,y_t}$ uniformly from the ordered tuples of $t$ distinct elements of $A$, without conditioning on $\brackets{A,y}\in E$. Let $W:=\abs{\set{i:y_i\in A'}}$ and put $h=\abs{A\cap A'}\le d/8$. For any fixed $J\subseteq[t]$ of size $j$, the entries in those positions form a uniform $j$-subset of $A$ when their order is forgotten. Hence
	\[
		\prob{y_i\in A'\text{ for every }i\in J}=\frac{\binom{h}{j}}{\binom{d}{j}}\le\brackets{\frac{h}{d}}^j\le\brackets{\frac18}^j.
	\]
	Since $2^W$ counts the subsets of positions whose entries all lie in $A'$, summing over $J\subseteq[t]$ gives $\expect{2^W}\le\brackets{9/8}^t$. Markov's inequality therefore gives
	\[
		\prob{W>t/3}\le 2^{-t\brackets{1/3-\log\brackets{9/8}}}<2^{-t/16}\le\delta/2.
	\]
	Under this same draw, richness of $A$ gives $\prob{\brackets{A,y}\in E}\ge\delta/2$. Consequently,
	\[
		\prob{\brackets{A,y}\in E\ \text{and}\ W\le t/3}\ge\prob{\brackets{A,y}\in E}-\prob{W>t/3}>0.
	\]
	Thus there exists a tuple $y$ for which $\brackets{A,y}\in E$ and $\brackets{A',y}$ is a NO input. At this tuple Alice must distinguish the two sets. All sets in $\cal{P}$ therefore require distinct deterministic messages, yielding the claimed bit bound.
\end{proof}

\begin{lemma}[Classical one-way core]
	\label{lem:ntm-classical}
	Suppose a proof-free one-way protocol from Bob to Alice has acceptance probability at least $5/8$ on a set $E$ of $\mu$-mass at least $\delta$, and at most $3/8$ on every NO input. If $\log\brackets{2/\delta}\le t/16$, its worst-case communication is $\Omega\brackets{t^2/\log t}$ bits, even with public and private coins.
\end{lemma}
\begin{proof}
	Let $c$ be the maximum length of Bob's message. For each set $A\subseteq[M]$ of size $d$, write
	\[
		\cal{Y}_A=\set{y\mid \brackets{A,y}\in\dom\brackets{f_E}}.
	\]
	Thus $\cal{Y}_A$ contains the tuples $y$ for which $\brackets{A,y}\in E$ and the tuples $y$ for which $\brackets{A,y}$ is an original NO input. For every $y\in\cal{Y}_A$, Alice outputs $f_E\brackets{A,y}$ with probability at least $5/8$. Indeed, she accepts with probability at least $5/8$ on $E$ and rejects with probability at least $1-3/8=5/8$ on every NO input.

	Repeat the protocol independently $L=\lceil32\ln\brackets{8M^t}\rceil$ times, using fresh public and private coins in each repetition. Bob sends all $L$ messages in one transmission, and Alice takes the majority of her $L$ outputs, breaking ties arbitrarily. Since there are $2^{c+1}-1$ binary words of length at most $c$, Bob can encode each message in exactly $c+1$ bits. The resulting transmission has length $L\brackets{c+1}$.

	Let $\omega$ denote all the random tapes used in these repetitions, and let $\Pi_\omega\brackets{A,y}$ denote Alice's majority output. Fix $A$ and $y\in\cal{Y}_A$. The $L$ indicators of a correct output are independent and each has mean at least $5/8$. If the majority is incorrect, at most half of the outputs are correct. By \Cref{lem:hoeffding},
	\[
		\probs{\omega}{\Pi_\omega\brackets{A,y}\ne f_E\brackets{A,y}}\le 2\exp\brackets{-2L\brackets{5/8-1/2}^2}=2e^{-L/32}\le\frac{1}{4M^t}.
	\]
	Keep $A$ fixed. There are at most $M^t$ ordered tuples in $\cal{Y}_A$. A union bound over these tuples gives
	\[
		\probs{\omega}{\exists y\in\cal{Y}_A\text{ such that }\Pi_\omega\brackets{A,y}\ne f_E\brackets{A,y}}\le\frac{\abs{\cal{Y}_A}}{4M^t}\le\frac14.
	\]

	Let $\cal{P}$ be the family from \Cref{lem:ntm-packing}. Call $A\in\cal{P}$ good for $\omega$ if Alice is correct for every $y\in\cal{Y}_A$ on those tapes. Each $A\in\cal{P}$ is good with probability at least $3/4$, so the expected number of good sets is at least $3\abs{\cal{P}}/4$. Fix one choice of all tapes attaining at least this many good sets. Bob's message is now a deterministic function of $A$.

	Take two distinct good sets $A,A'\in\cal{P}$. By \Cref{lem:ntm-packing}, there is a single tuple $y$ such that $\brackets{A,y}\in E$ and $\brackets{A',y}$ is a NO input. In particular, $y\in\cal{Y}_A\cap\cal{Y}_{A'}$. Since both sets are good, Alice outputs one on $\brackets{A,y}$ and zero on $\brackets{A',y}$. Her input $y$ and her tapes are the same in both executions, so Bob must send different messages on $A$ and $A'$. Counting the possible messages therefore gives
	\[
		2^{L\brackets{c+1}}\ge\frac{3\abs{\cal{P}}}{4},\qquad L\brackets{c+1}\ge\log\brackets{\frac{3\abs{\cal{P}}}{4}}=\Omega\brackets{M}.
	\]
	Finally, $L=O\brackets{t\log M}$ and $M=t^3$, so $c+1=\Omega\brackets{t^2/\log t}$. Since $t^2/\log t$ tends to infinity, $c=\Omega\brackets{t^2/\log t}$ as claimed.
\end{proof}

Before proving the version where the message is quantum, we introduce a lemma from~\cite{klauck2014resultsquantummessages}.
\begin{lemma}[Klauck--Podder simulation on finite input sets, \cite{klauck2014resultsquantummessages}, Theorem 3.1]\label{lem:ntm-kp}
	Let $\cal{X}$ and $\cal{Y}$ be nonempty finite sets, and let $g\colon\cal{X}\times\cal{Y}\rightharpoonup\bit$ be a partial Boolean function. The sender receives $x\in\cal{X}$, and the receiver receives $y\in\cal{Y}$ and outputs the answer. Write $D^1\brackets{g}$ for the deterministic one-way bit cost and $Q^{1,*}\brackets{g}$ for the one-way qubit cost even with prior entanglement. A quantum protocol $\Pi$ must satisfy $\prob{\Pi\brackets{x,y}\ne g\brackets{x,y}}\le 1/3$ for every $\brackets{x,y}\in\dom\brackets{g}$. Then
	\[
		D^1\brackets{g}=O\brackets{Q^{1,*}\brackets{g}\,\log\brackets{2\abs{\cal{Y}}}}.
	\]
\end{lemma}

\begin{lemma}[Quantum one-way core]
	\label{lem:ntm-quantum}
	Under the same certified-mass and pointwise soundness hypotheses as \Cref{lem:ntm-classical}, a proof-free protocol sending a single quantum message from Bob to Alice requires $\Omega\brackets{t^2/\log t}$ qubits, even with prior entanglement.
\end{lemma}
\begin{proof}
	Apply the simulation to $g=f_E$ with Bob as sender. His input space is $\cal{X}=\set{A\subseteq[M]:\abs{A}=M/16}$. Alice's input space $\cal{Y}$ consists of the ordered $t$-tuples of distinct elements of $[M]$, so
	\[
		\abs{\cal{Y}}=M\brackets{M-1}\cdots\brackets{M-t+1}\le M^t, \qquad \log\abs{\cal{Y}}\le t\log M.
	\]
	The domain of $f_E$ consists of the certified YES pairs in $E$ and every original NO pair. The verifier's acceptance gap holds on this domain.

	Write $q$ for the communicated qubits. To realize joint acceptance at the receiver, Bob performs his local decision measurement and includes its one-bit outcome with his message. Bob receives no further information, and his local measurement commutes with Alice's operations on her own registers. Alice accepts exactly when both outcomes are accepting. Independent parallel repetition a constant number of times, followed by majority at Alice, reduces error from $3/8$ to at most $1/3$ at cost $O\brackets{q+1}$ qubits in one transmission. Each repetition uses fresh local randomness and an independent copy of the shared state. Shared random bits, if present, can be generated by local measurements on additional entangled pairs.

	Since $\abs{\cal{Y}}\ge2$, Lemma~\ref{lem:ntm-kp} gives
	\[
		D^{B\to A}\brackets{f_E}=O\brackets{\brackets{q+1}\log\abs{\cal{Y}}} =O\brackets{\brackets{q+1}t\log M}.
	\]
	Lemma~\ref{lem:ntm-packing} gives $D^{B\to A}\brackets{f_E}=\Omega\brackets{M}$ under the stated mass hypothesis. Combining these estimates yields
	\[
		q+1=\Omega\brackets{\frac{M}{t\log M}} =\Omega\brackets{\frac{t^2}{\log t}}.
	\]
	The right-hand side diverges, so the additive constant is absorbed.
\end{proof}

In the forward direction the level-one sampler uses $O\brackets{\log t}$ classical bits, or the same number of qubits in the computational basis. In the reverse direction, the two lemmas also give a total-cost lower bound of $\Omega\brackets{t}$ when Merlin supplies a shared \emph{classical} proof. Indeed, some proof of length at most $w$ certifies mass at least $2^{-(w+1)}$ by completeness and counting. If $w+2\le t/16$, fixing that proof preserves soundness and the applicable one-way lemma gives $\Omega\brackets{t^2/\log t}$ verifier communication. Otherwise the proof length alone is $\Omega\brackets{t}$.
\section{Round reduction and the adjacent-message hierarchy}\label{sec:round-reduction}

At level $2$, Bob holds $A$ and the pairs $\brackets{T_i,P_i}$, while Alice holds the tables $F_i$. In the sampler, Bob speaks first. Suppose instead that Alice speaks first. What can she tell Bob about $F_i\brackets{T_i}$ before she learns $T_i$? We will find a family of tables on which Bob can reconstruct Alice's first message from the public randomness. The remaining messages will give a verifier for level $1$, with Bob speaking first. The same argument removes one message at every higher level.

\begingroup
\definecolor{rrink}{HTML}{23394A}
\definecolor{rrline}{HTML}{76909D}
\definecolor{rrteal}{HTML}{176A70}
\definecolor{rrfill}{HTML}{D9EFF0}
\definecolor{rrlight}{HTML}{F0F3F4}
\tikzset{rr picture/.style={x=1cm,y=1cm,text=rrink,font=\small},rr head/.style={anchor=west,font=\sffamily\bfseries\small},rr label/.style={font=\sffamily\footnotesize},rr cell/.style={draw=rrline,fill=white,line width=.45pt},rr hit/.style={draw=rrteal,fill=rrfill,line width=1pt},rr pale/.style={draw=rrline,fill=rrlight,line width=.45pt}}
\newcommand{\rrcell}[5]{%
	\path[#4] (#1,#2) rectangle ++(#3,.61);
	\node at ({#1+#3/2},{#2+.305}) {#5};
}

\subsection{Lifting a distribution on YES inputs}\label{subsec:rr-lift}

Consider the lift from level $k$ to level $k+1$ in \Cref{def:nested-table-mixing}. Keep the names $X$ and $Y$ from that definition. Player $Y$ sends the first message of $S_k$, and $X$ sends the first message of $S_{k+1}$. We use the following inputs.
\begin{itemize}
	\item At level $k$, player $X$ holds $x$ and player $Y$ holds $y$. For every address $\alpha=\brackets{i,a,\tau}$, let $g_\alpha\brackets{y}$ be the response prescribed by $Y$'s old local rule at that address. Include the terminal bit if $Y$ makes the old decision.
	\item At level $k+1$, player $X$ holds $\brackets{x,P,T}$ and player $Y$ holds $F$. Write $F\brackets{T}$ for the vector whose $\alpha$-th coordinate is $F_\alpha\brackets{T_\alpha}$. Thus $F\brackets{T}\oplus P$ is the vector of decoded responses.
\end{itemize}
There are $h$ addresses. Put $H_\alpha=2^{\ell_\alpha}$, $H=\max_\alpha H_\alpha$, $\cal{Z}=\prod_\alpha\bit^{\ell_\alpha}$, and $D=\abs{\cal{Z}}=\prod_\alpha H_\alpha$. At level $1$, the rows are indexed by $i$, and $g_i\brackets{y}=y_i$. At higher levels a row also specifies the turn and its preceding transcript.

\begin{definition}[Lift of a distribution on YES inputs]\label{def:rr-positive-lift}
	Let $\mu$ be a distribution supported on the YES inputs of $\mathsf{NTM}_{k,t}$. Define $\mu^+$ by the following experiment.
	\begin{enumerate}
		\item Draw $\brackets{x,y}\sim\mu$. Independently draw every entry in row $\alpha$ of $F$ uniformly from $\bit^{\ell_\alpha}$, independently across all rows and columns.
		\item Draw $T$ uniformly from $[U]^h$, independently of the old pair and $F$. For every address set $P_\alpha=F_\alpha\brackets{T_\alpha}\oplus g_\alpha\brackets{y}$.
		\item Give $\brackets{x,P,T}$ to $X$ and $F$ to $Y$. Their joint input has distribution $\mu^+$.
	\end{enumerate}
\end{definition}

Why does this give a YES input? Fix an old pair and a public index $i$. The first decoded response equals the first old response. Whenever the two executions have the same old transcript so far, $X$ uses the same local rule, and at the next address of $Y$ the two copies of $F_\alpha\brackets{T_\alpha}$ cancel. Induction on the transcript gives the same decision bit for this $i$, including when the bit itself is a decoded response. This holds for every $i\in[t]$. In particular the construction preserves both YES and NO whenever the decoded vector is $g\brackets{y}$. Also, under the experiment defining $\mu^+$, the old pair still has law $\mu$ after fixing $F,T$. The mask was computed only after these choices.

\begin{theorem}[Removing the first verifier message]\label{thm:rr-eliminate}
	Let $m\ge2$ and fix Merlin's proof $z$, possibly empty. Suppose a classical verifier with $m$ messages for level $k+1$ starts with $Y$, the table holder, sending at most $c$ bits. The final receiver accepts with probability at least $a$ on a set of $\mu^+$-mass at least $\delta>0$, and with probability at most $b$ on every lifted NO input. Let $\cal{X}$ be the old input space of $X$. For $\eps>0$, set
	\[
		B=\abs{\cal{X}}DU^h,\qquad R=\left\lceil\frac{\ln\brackets{16B/\delta}}{2\eps^2}\right\rceil,\qquad \Delta=\brackets{c+1}R+\log\brackets{1/\delta}+3.
	\]
	If $U/(3Hh^2)\ge\ln\brackets{Dh}+2\Delta\ln 2+1$, there is a verifier at level $k$ with $m-1$ messages, starting with $X$ and with the same final receiver. The probability that this receiver accepts is at least $a-\eps$ on a set of $\mu$-mass at least $\delta^2/16$, and at most $b+\eps$ on every old NO input. Each surviving message has its old length bound, except that the final message may use one additional bit when $X$ is the final receiver.
\end{theorem}
We prove this theorem in the sections below.

\subsection{Finding tables with the same first messages}\label{subsec:rr-cell}

Write $v\brackets{x,P,T,F}$ for the probability that the final receiver accepts at this particular lifted input and fixed proof. The random choices in $v$ are the public and private coins of the verifier. The mass $\delta$ instead refers to a draw of the input from $\mu^+$. To remove the opening message we first approximate $v$ on a family of tables. On unspecified inputs or histories, complete missing local rules with dummy messages and a default output. Truncate any overlong message to its prescribed bound. No truncation occurs on a promised execution. We can then evaluate the protocol on every syntactically valid input.

\begin{lemma}[A family with a common first-message vector]\label{lem:rr-cell}
	There exist a list of $R$ full random tapes $\omega_1,\cdots,\omega_R$, a family of tables $\cal{D}$, and messages $\lambda_1,\cdots,\lambda_R$ with the following properties.
	\begin{enumerate}
		\item Let $\cal{F}$ be the set of all possible inputs $F=\brackets{F_\alpha}_\alpha$ of player $Y$. We have
        \[
        	\frac{\abs{\cal{D}}}{\abs{\cal{F}}}\ge 2^{-\Delta}.
        \]
        Conditional on $F\in\cal{D}$, a $\mu^+$ input is certified at threshold $a$ with probability at least $\delta/2$.
		\item For every $F\in\cal{D}$, the first message on tape $j$ is $\lambda_j$. For every $F\in\cal{D}$ and every opposite input $\brackets{x,P,T}$, let $u=\brackets{x,P,T,F}$ and let $v_{\omega_j}\brackets{u}\in\bit$ be the final receiver's output on the fixed tape $\omega_j$. The empirical acceptance probability on the fixed list satisfies
        \[
        	\bar v\brackets{u}=\frac{1}{R}\sum_{j=1}^{R}v_{\omega_j}\brackets{u},\qquad \abs{\bar v\brackets{u}-v\brackets{u}}\le\eps.
        \]
The simulation draws a public index $j$ uniformly from $[R]$. Both players know that the opening word on tape $\omega_j$ is $\lambda_j$, so they execute turns $2,\cdots,m$ with that word already in the transcript. For each $j$ the final receiver outputs $v_{\omega_j}\brackets{u}$. Hence the simulation accepts $u$ with probability exactly $\bar v\brackets{u}$.
	\end{enumerate}
\end{lemma}
\begin{proof}
    \textbf{Step 1: Fixing a good tuple of tapes for every $F$.} A full tape $\omega$ specifies the public coins and both private tapes, sampled with their original joint law. For a fixed input $u$, let $v_\omega\brackets{u}$ be the final receiver's output bit. Draw $R$ independent tapes. On each fixed $u$, the empirical acceptance $\bar v\brackets{u}=R^{-1}\sum_{j=1}^R v_{\omega_j}\brackets{u}$ has mean $v\brackets{u}$. By \Cref{lem:hoeffding},
	\[
		\probs{\omega_1,\cdots,\omega_R}{\abs{\bar v\brackets{u}-v\brackets{u}}>\eps}\le 2\exp\brackets{-2R\eps^2}.
	\]
	Fix a table collection $F$. There are $B=\abs{\cal{X}}DU^h$ choices for the opposite input, since $P$ has $D$ possible values and $T$ has $U^h$. Call $F$ accurate if the estimate is within $\eps$ for every one of these choices. A union bound gives probability at most $2B\exp\brackets{-2R\eps^2}\le\delta/8$ that this fixed $F$ is inaccurate. Averaging first over uniform $F$ shows that the expected fraction of inaccurate tables is at most $\delta/8$. Fix one list of tapes attaining this bound. Let $\cal{F}$ be the set of all complete table inputs $F$ of player $Y$. Draw one list $\Omega=\brackets{\omega_1,\cdots,\omega_R}$ of independent full verifier tapes. We use this same list to test every $F\in\cal{F}$. For a fixed list $\Omega$, let $\cal{B}\brackets{\Omega}$ be the set of all $F$ for which there exists an opposite input $\brackets{x,P,T}$ at which the empirical acceptance probability on $\Omega$ differs from $v\brackets{x,P,T,F}$ by more than $\eps$.

    For each fixed $F$, the preceding union bound over $\brackets{x,P,T}$ gives $\probs{\Omega}{F\in\cal{B}\brackets{\Omega}}\le\delta/8$. By linearity of expectation, the expected fraction of tables that fail on the same random list is therefore
    \[
    	\expectc{\Omega}{\frac{\abs{\cal{B}\brackets{\Omega}}}{\abs{\cal{F}}}}=\frac{1}{\abs{\cal{F}}}\sum_{F\in\cal{F}}\probs{\Omega}{F\in\cal{B}\brackets{\Omega}}\le\frac{\delta}{8}.
    \]
    Fix one list $\Omega^*=\brackets{\omega_1^*,\cdots,\omega_R^*}$ for which this fraction is at most $\delta/8$, and discard $\cal{B}\brackets{\Omega^*}$. For every remaining $F$, the empirical acceptance probability on $\Omega^*$ is within $\eps$ of $v\brackets{x,P,T,F}$ simultaneously for every $\brackets{x,P,T}$.

    \textbf{Step 2: Fixing a good tuple of first messages.} On tape $j$, player $Y$'s first message is a function of $F$ alone, since the proof is fixed and $X$ has yet to speak. Partition the accurate tables by their vector of first messages on the $R$ tapes. There are at most $K=2^{\brackets{c+1}R}$ parts because fewer than $2^{c+1}$ binary messages have length at most $c$. Discard each part of mass less than $\delta/\brackets{8K}$, where the mass is measured among \emph{all} tables. Together these parts have mass at most $\delta/8$. The marginal of $F$ under $\mu^+$ is uniform, so removing the inaccurate tables and these small parts together removes certified mass at most $\delta/4$. The resulting parts therefore contain certified mass at least $3\delta/4$. Their total mass is at most one, so some part $\cal{D}$ has conditional certified mass at least $\delta/2$. Its density is at least $\delta/\brackets{8K}=2^{-\Delta}$.

	Let $\lambda_j$ be the first message common to $\cal{D}$ on tape $j$. The new protocol draws a public $j$ uniformly from $[R]$. Player $X$ inserts $\lambda_j$ in its local transcript. Player $Y$ computes its state just after sending that message. From the second turn onward each player runs its original rule with its designated coins from $\omega_j$. The final receiver is the same player and gives the same output as on that tape. Thus the new acceptance probability is exactly $\bar v\brackets{u}$.
\end{proof}

\subsection{How much does restricting the tables change the selected entries?}\label{subsec:rr-collision}

Before the restriction, a fixed $T$ selects an independent uniform message in each row. Every $\xi\in\cal{Z}$ therefore has probability $1/D$. After restricting to $\cal{D}$, define
\[
	\pi_T\brackets{\xi}=\probs{F\text{ uniform in }\cal{D}}{F\brackets{T}=\xi},\qquad \Lambda\brackets{T,\xi}=D\pi_T\brackets{\xi}.
\]
A vector that never occurs has $\Lambda=0$. A vector twice as likely as under the uniform law has $\Lambda=2$. We need a bound on the average of $\Lambda^2$ because restricting the tables can make the selected messages in different rows dependent.

\begin{lemma}[Second moment of the selected-message distribution]\label{lem:rr-moment}
	Under the width assumption of \Cref{thm:rr-eliminate}, if $T$ is uniform on $[U]^h$ and $\xi$ is independently uniform on $\cal{Z}$, then $\expectc{T,\xi}{\Lambda\brackets{T,\xi}^2}\le4$.
\end{lemma}
\begin{proof}
	First draw $F,F'$ independently and uniformly from all table collections. Fix a row $\alpha$ and let $J_\alpha=\abs{\set{u\in[U]\mid F_\alpha\brackets{u}=F'_\alpha\brackets{u}}}$. For each column, the two independent uniform entries agree with probability $1/H_\alpha$. Different columns use independent entries, so $J_\alpha$ has mean $U/H_\alpha$ and is a sum of independent indicators. Let $\cal{B}$ be the event that some row has $J_\alpha>\brackets{1+1/h}U/H_\alpha$. Applying \Cref{lem:chernoff} in each row with relative excess $1/h$ and taking a union bound gives
	\[
		\prob{\cal{B}}\le\sum_\alpha\exp\brackets{-\frac{U}{3H_\alpha h^2}}\le h\exp\brackets{-\frac{U}{3Hh^2}}.
	\]
	Now condition on both $F,F'$ lying in $\cal{D}$. This event has probability at least $2^{-2\Delta}$ because the two full tables were drawn independently. By \Cref{lem:union-conditioning}, the conditional probability of $\cal{B}$ is at most $2^{2\Delta}h\exp\brackets{-U/(3Hh^2)}$.

	Under this conditional law draw an independent uniform $T$. We count the event $F\brackets{T}=F'\brackets{T}$ in two orders. Given $F,F'$, the selector in row $\alpha$ must hit one of the $J_\alpha$ agreeing columns. The selectors are independent, so the probability is $\prod_\alpha\brackets{J_\alpha/U}$. Outside $\cal{B}$ this product is at most $\brackets{1+1/h}^h/D$. On $\cal{B}$ we use the upper bound one. On the other hand, given $T$, the two selected vectors are independent with law $\pi_T$, so the probability of agreement is $\sum_z\pi_T\brackets{\xi}^2$. Equating the averages and multiplying by $D$ gives
	\[
		\expectc{T,\xi}{\Lambda\brackets{T,\xi}^2}=D\expectc{T}{\sum_{\xi}\pi_T\brackets{\xi}^2}\le\brackets{1+1/h}^h+Dh\,2^{2\Delta}\exp\brackets{-\frac{U}{3Hh^2}}.
	\]
	The first term is at most $e$. The width assumption makes the second term at most $e^{-1}$, and $e+e^{-1}<4$.
\end{proof}

\subsection{Choosing a table from the old input}\label{subsec:rr-representatives}

\begin{proof}[Completion of the proof of \Cref{thm:rr-eliminate}]
	We now give the players an actual protocol on an old input $\brackets{x,y}$. In the distribution $\mu^+$, we formed $P$ using both $F$ and $y$. In a protocol $X$ sees only $x$, so it needs a single public choice of $P$ and $T$. Player $Y$, who sees $y$, will then choose a compatible table using only its own input. To remove $Y$'s first message, we must turn an old input $\brackets{x,y}$ into a lifted input whose table belongs to $\cal{D}$ and whose decoded responses agree with $g\brackets{y}$. Membership in $\cal{D}$ lets both players reconstruct the opening message on the sampled public tape. Agreement with $g\brackets{y}$ ensures that the lift preserves all $t$ decision bits. The reduction looks like:
    \begin{enumerate}
        \item Fix selectors $T^*$ and a mask $P^*$ in advance, so $X$ can supply $\brackets{x,P^*,T^*}$ locally.
        \item Player $Y$ computes $\xi=P^*\oplus g\brackets{y}$ and looks up a representative $F\in\cal{D}$ satisfying $F\brackets{T^*}=\xi$.
    \end{enumerate}
    The quantitative issue is how to choose these public data so that enough old YES inputs have a representative on which the lifted verifier accepts with probability at least $a$. We choose the best representative for each attainable vector, use the second-moment bound to pass from the law $\pi_T$ to a uniform vector, and then average over masks. This leaves certified mass at least $\delta^2/16$ at threshold $a-\eps$ after simulation. Every old NO input either has a representative that lifts it to a NO input or leads the final receiver to reject, giving acceptance at most $b+\eps$ in both cases. We first choose how to represent each vector $\xi$, and then fix $T$ and $P$.

	\paragraph{Choosing one table for each vector.} For fixed $T,\xi$, put $\cal{D}_{T,\xi}=\set{F\in\cal{D}\mid F\brackets{T}=\xi}$. If $F$ belongs to this family, define its score by
	\[
		s_F\brackets{T,\xi}=\probs{\brackets{x,y}\sim\mu}{v\brackets{x,\xi\oplus g\brackets{y},T,F}\ge a}.
	\]
	The draw here is from the original YES distribution $\mu$. For every old pair in this draw, the mask $\xi\oplus g\brackets{y}$ makes the lifted input YES. Thus the score counts precisely the old pairs for which this particular table gives certified acceptance. Choose a table $F_{T,\xi}$ of largest score in $\cal{D}_{T,\xi}$, breaking ties by a fixed order, and write $s\brackets{T,\xi}$ for its score. If $\cal{D}_{T,\xi}$ is empty, put $F_{T,\xi}=\bot$ and $s\brackets{T,\xi}=0$. These choices use the distribution $\mu$ and the verifier, both fixed before the actual inputs arrive.

	\paragraph{Returning to a uniform vector.} Conditional on $F\in\cal{D}$ in the lifted experiment, $T$ is still uniform. Given $T$, the selected vector $\xi$ has law $\pi_T$, and the old pair independently has law $\mu$. In each nonempty family $\cal{D}_{T,\xi}$, the maximum score is at least the average score of its tables. The conditional certification bound in \Cref{lem:rr-cell} therefore gives
	\[
		\frac{\delta}{2}\le\expectc{T}{\sum_{\xi\in\cal{Z}}\pi_T\brackets{\xi}s\brackets{T,\xi}}=\expectc{T,\xi}{\Lambda\brackets{T,\xi}s\brackets{T,\xi}},
	\]
	where the last expectation draws $T,\xi$ independently and uniformly. Since $0\le s\le1$, \Cref{lem:moment-transfer,lem:rr-moment} give
	\[
		\brackets{\delta/2}^2\le\brackets{\expectc{T,\xi}{\Lambda s}}^2\le\expectc{T,\xi}{\Lambda^2}\expectc{T,\xi}{s}\le4\expectc{T,\xi}{s}.
	\]
	Hence there is a fixed $T^*$ with $\expectc{\xi}{s\brackets{T^*,\xi}}\ge\delta^2/16$ for uniform $\xi$.

	\paragraph{Fixing the mask.} Draw $\brackets{x,y}\sim\mu$ and, independently, a uniform $P\in\cal{Z}$. Set $\xi=P\oplus g\brackets{y}$. For each fixed old pair the map $P\mapsto \xi$ is a bijection. Equivalently, we may draw $\xi$ uniformly and independently of the old pair and then set $P=\xi\oplus g\brackets{y}$. Under this second description the probability of obtaining a representative whose lifted acceptance reaches $a$ is exactly $\expectc{\xi}{s\brackets{T^*,\xi}}$. Averaging under the first description therefore gives a fixed $P^*$ for which the same event has $\mu$-mass at least $\delta^2/16$. Fix $T^*,P^*$ and the representative table for each $\xi$ in the protocol description.

	\paragraph{Running the reduced verifier.} Player $X$ supplies $\brackets{x,P^*,T^*}$. Player $Y$ computes $\xi=P^*\oplus g\brackets{y}$ and looks up $F_{T^*,\xi}$. If a representative exists, the players run the simulation from \Cref{lem:rr-cell} with that table. In each row its decoded message is $\xi_\alpha\oplus P^*_\alpha=g_\alpha\brackets{y}$. Thus all $t$ old decision bits are preserved. On the YES set just obtained the final receiver accepts with probability at least $a-\eps$. For every old NO pair with a representative, its lift is NO, so the final receiver accepts with probability at most $b+\eps$.

	It remains to specify the output when $F_{T^*,\xi}=\bot$. Only $Y$ can detect this case from its input. The following rule makes the output well defined for either last receiver.
	\begin{itemize}
		\item If $Y$ receives the last message, it sends dummy messages of admissible lengths whenever it must speak on an empty family, and rejects at the end. On a nonempty family it uses the simulated receiver's decision.
		\item If $X$ receives the last message, $Y$ prefixes that message with one bit indicating whether a representative exists. A zero makes $X$ reject. A one makes $X$ use the remaining message and the simulated receiver's decision. On an empty family $Y$ uses dummy messages for its ordinary transmissions.
	\end{itemize}
	The flag is part of the last transmission. The old first message is reconstructed locally, $X$ sends the first surviving message, and the last receiver has rejection probability one on every empty family. This proves all the bounds.
\end{proof}

The same final-receiver rule can be used when only the last message is quantum. The classical random tapes then determine the prefix, and $v_\omega$ is the conditional probability that the last receiver's measurement accepts. Its value lies in $[0,1]$, as required by \Cref{lem:hoeffding}. If a flag is needed, $Y$ includes one qubit in the computational basis in the last transmission, and $X$ reads that qubit before using the simulated decision. The classical prefix leaves the shared state for the final one-way stage untouched.

\subsection{Fixing Merlin's proof and repeating the reduction}\label{subsec:rr-iterate}

Let $\mu_1$ be the level-one distribution from \Cref{lem:ntm-packing}, and define $\mu_{k+1}=\mu_k^+$ by \Cref{def:rr-positive-lift}. Call the player opposite the first sender of $S_k$ the \emph{hard starter} at level $k$. At level $1$ this is Bob, who holds $A$.

\begin{theorem}[Lower bound for the hard starter]\label{thm:rr-oriented}
	Fix $r\ge1$. For all sufficiently large powers of two $t$, every classical MA protocol for $\mathsf{NTM}_{r,t}$ using at most $r$ alternating messages from the hard starter has total cost $\Omega_r\brackets{t}$.
\end{theorem}
\begin{proof}
	Use $r$ scheduled turns with the prescribed starter. A shorter execution can be padded at the end. The receiver that has obtained the decision forwards that bit on the next turn, and each subsequent receiver forwards it in turn. If termination varies across executions, a constant-size tag on each message distinguishes ordinary messages from padding that carries the decision. Thus the receiver on turn $r$ has the original output, and padding costs $O\brackets{r}$ bits. Let $C$ bound the padded total cost and $w$ the proof length. Suppose for a contradiction that
	\[
		C\le\frac{t}{100\cdot2^{r-1}}.
	\]

	\paragraph{Fix one proof.} For each proof $z$ of length at most $w$, let $E_z\brackets{2/3}$ be its certified set as in \Cref{def:certified-mass}. Completeness implies that these sets cover the support of $\mu_r$. Since binary strings of lengths $0,\cdots,w$ give $2^{w+1}-1$ possible proofs,
	\[
		1\le\sum_{z}\mu_r\brackets{E_z\brackets{2/3}}\le\brackets{2^{w+1}-1}\max_z\mu_r\brackets{E_z\brackets{2/3}}.
	\]
	Fix a maximizing proof $z^*$. Its certified mass $\delta_0$ is at least $2^{-\brackets{w+1}}$. Soundness holds for every proof at every NO pair, so the same $z^*$ gives acceptance at most $1/3$ at each NO pair. From now on both players have $z^*$ in the protocol description.

	\paragraph{Follow one removal.} Set $\eps=1/\brackets{100r}$. After $s$ removals the verifier has $r-s$ messages for level $r-s$. It starts with the hard starter, accepts a set of $\mu_{r-s}$-mass at least $\delta_s$ with probability at least $a_s=2/3-s\eps$, and accepts each NO input with probability at most $b_s=1/3+s\eps$. The last message has length at most $C+s$: a removal adds one bit only when the player choosing the representative must tell the final receiver whether a representative exists. At a lift from $k$ to $k+1$, the hard starter is the table holder $Y$. After removing its opening message the new first sender is $X$, opposite the old sampler's first sender $Y$. Thus \Cref{thm:rr-eliminate} gives exactly the required orientation at the next level, and we may take $\delta_{s+1}=\delta_s^2/16$. \Cref{fig:rr-iteration} records what happens to the mass and soundness bound.

	\paragraph{Check the mass and the table width.} Put $u_s=\log\brackets{1/\delta_s}$. Each completed step gives $u_{s+1}=2u_s+4$, and initially $u_0\le w+1$. Thus
	\[
		u_s\le2^s\brackets{w+5}-4,\qquad \log\brackets{2/\delta_s}=1+u_s\le t/100+5\cdot2^{r-1}\le t/16
	\]
	for $s\le r-1$ and sufficiently large $t$ at fixed $r$. To justify the next step, suppose $s<r-1$ and take $k=r-s-1$. The opening length is at most $C+s\le t$ for sufficiently large $t$, and $u_s\le t$. Recall $p=\brackets{k+1}^2$ and the parameters $U,V$ of \Cref{def:nested-table-mixing}. We have $t,N_k,h,H\le V$, $\log\abs{\cal{X}}\le N_k$, $\log D\le h\log H$, and $\log U\le12p\log V+1$. Since $\log B=\log\abs{\cal{X}}+\log D+h\log U$, substitution gives
	\[
		\log B=O_r\brackets{V\log V},\qquad R=O_r\brackets{V\log V},\qquad \Delta=O_r\brackets{V^2\log V}.
	\]
	On the other hand $U\ge V^{12p}$, so $U/(3Hh^2)\ge V^{12p-3}/3$. Since $p\ge4$, this eventually exceeds $\ln\brackets{Dh}+2\Delta\ln2+1$. This verifies the width hypothesis before each application of the theorem.

	\paragraph{Apply the level-one bound.} After $r-1$ removals, Bob sends one message to Alice, who determines the result. Its length is at most $C+r-1$. Its certified mass satisfies $\log\brackets{2/\delta_{r-1}}\le t/16$, and its thresholds satisfy
	\[
		a_{r-1}\ge2/3-1/100>5/8,\qquad b_{r-1}\le1/3+1/100<3/8.
	\]
	By \Cref{lem:ntm-classical}, the last transmission requires $\Omega\brackets{t^2/\log t}$ bits. This exceeds $C+r-1$ for sufficiently large $t$. When $r=1$ the same comparison applies immediately after fixing the proof. The padding overhead $O\brackets{r}$ leaves the asserted lower bound on the original cost.
\end{proof}

\begin{figure}[H]
	\centering
	\resizebox{\linewidth}{!}{%
		\begin{tikzpicture}[x=1cm,y=1cm,font=\small,inner sep=1pt]
			\definecolor{iterink}{HTML}{223746}
			\definecolor{iterteal}{HTML}{176A70}
			\definecolor{iterline}{HTML}{9EADB3}
			\tikzset{iter group/.style={font=\sffamily\bfseries\small,text=iterink},iter head/.style={font=\sffamily\small,align=center,text=iterink}}
			\fill[black!5] (0,3.05) rectangle (4.20,4.55);
			\fill[iterteal!11] (4.20,3.05) rectangle (8.00,4.55);
			\fill[blue!5] (8.00,3.05) rectangle (15.20,4.55);
			\node[iter group] at (2.10,4.24) {Reduction stage};
			\node[iter group] at (6.10,4.24) {Over YES inputs};
			\node[iter group] at (11.60,4.24) {Over verifier coins at a fixed input};
			\node[iter head] at (.88,3.53) {Removals\\$s$};
			\node[iter head] at (2.98,3.53) {Level and\\messages left};
			\node[iter head] at (6.10,3.53) {Certified mass\\under $\mu_{r-s}$, at least};
			\node[iter head] at (9.80,3.53) {Acceptance on each\\certified YES, at least};
			\node[iter head] at (13.40,3.53) {Acceptance on each\\NO, at most};
			\fill[iterteal!5] (0,.05) rectangle (15.20,.80);
			\foreach \y/\step/\lev/\mass/\yes/\no in {
				2.675/0/r/{\delta_0\ge 2^{-(w+1)}}/{2/3}/{1/3},
				1.925/1/{r-1}/{\delta_0^2/16}/{2/3-\eps}/{1/3+\eps},
				1.175/s/{r-s}/{16\brackets{\delta_0/16}^{2^s}}/{2/3-s\eps}/{1/3+s\eps},
				.425/{r-1}/1/{\delta_{r-1}\ge 2^{1-t/16}}/{2/3-(r-1)\eps}/{1/3+(r-1)\eps}}{
				\node at (.88,\y) {$\step$};
				\node at (2.98,\y) {$\lev$};
				\node at (6.10,\y) {$\mass$};
				\node at (9.80,\y) {$\yes$};
				\node at (13.40,\y) {$\no$};
			}
			\foreach \y in {.05,.80,1.55,2.30,3.05,4.55}{\draw[iterline,thin] (0,\y)--(15.20,\y);}
			\foreach \x in {4.20,8.00}{\draw[iterline,thin] (\x,.05)--(\x,4.55);}
		\end{tikzpicture}%
	}
	\caption{Read each row after $s$ opening messages have been removed, with the same proof $z^*$ fixed throughout. A removal guarantees at least $\delta_s^2/16$ certified mass at the next level and changes each acceptance threshold by $\eps=1/\brackets{100r}$. Thus $\log\brackets{1/\delta_s}\le 2^s\brackets{w+5}-4$. At level $1$, the cost assumption gives $\log\brackets{2/\delta_{r-1}}\le t/16$, while the YES and NO thresholds are respectively above $5/8$ and below $3/8$. These are the three hypotheses used in \Cref{lem:ntm-classical}. For $r=1$ the initial row is already the final row.}
	\label{fig:rr-iteration}
\end{figure}

\subsection{Allowing either player to start}\label{subsec:rr-pairing}

\begin{theorem}[Adjacent-message hierarchy]\label{thm:rr-hierarchy}
	For each fixed $r\ge1$ and all sufficiently large powers of two $t$, the paired problem $P_{r,t}$ from \Cref{sec:nested-table-mixing} has total explicit input length $t\le N\le t^{d_r}$ for a constant $d_r$. For either prescribed first sender,
	\[
		\mathsf{R}_{r+1}\brackets{P_{r,t}}=O_r\brackets{\log t},\qquad \mathsf{MA}_{r}\brackets{P_{r,t}}=\Omega_r\brackets{t}.
	\]
	The final receiver in the upper protocol accepts every YES input with probability one.
\end{theorem}
\begin{proof}
	Fix the first sender. The two copies in $P_{r,t}$ have opposite sampler orientations. Fix the copy whose sampler starts with this sender to a public YES input. Such an input exists at level $1$, and \Cref{def:rr-positive-lift} supplies one at every higher level. Each player inserts its own half of the fixed input locally. The AND of the two copies now equals the value of the remaining copy, for which the prescribed first sender is the hard starter. An $r$-message MA verifier for the pair would therefore give an $r$-message MA verifier of the same cost for that oriented block. \Cref{thm:rr-oriented} gives the lower bound.

	For the upper bound run both samplers on the same uniform public $i$. Start the matching sampler on turn $1$ and the other sampler on turn $2$. On each overlapping turn the same player speaks in both samplers, so it concatenates the two messages of known lengths. The receiver at turn $r$ obtains the first sampler's output and is the sender at turn $r+1$. It appends that output bit to the second sampler's last message, as in \Cref{fig:rr-pairing}. The receiver at turn $r+1$ computes the second output and takes their AND. This costs $2b_r+1=O_r\brackets{\log t}$ bits by \Cref{lem:ntm-sampler}.

	Both outputs are one on a paired YES input for every $i$. On a paired NO input at least one block is NO. Acceptance requires the test for that block to pass, which happens with probability at most $1/3$. This uses only the marginal distribution of $i$ in that block. Finally each block has at least $t$ input bits and has polynomial length in $t$ at fixed $r$ by \Cref{lem:ntm-sampler}. This gives the claimed bounds on $N$.
\end{proof}

\begin{figure}[H]
	\centering
	\resizebox{.97\linewidth}{!}{%
		\begin{tikzpicture}[rr picture]
			\foreach \x/\lab in {3.2/1,5.35/2,7.5/{\cdots},9.65/r,11.8/{r+1}}{\node at ({\x+1.06},2.00) {$\lab$};}
			\node[rr head] at (0,2.00) {Global turn};
			\node[rr label,anchor=west] at (0,1.31) {Matching sampler};
			\node[rr label,anchor=west] at (0,.66) {Swapped sampler};
			\rrcell{3.2}{1.00}{2.15}{rr cell}{$u_1$}
			\rrcell{5.35}{1.00}{2.15}{rr hit}{$u_2$}
			\rrcell{7.5}{1.00}{2.15}{rr hit}{$\cdots$}
			\rrcell{9.65}{1.00}{2.15}{rr hit}{$u_r$}
			\rrcell{11.8}{1.00}{2.15}{rr pale}{output bit}
			\rrcell{3.2}{.35}{2.15}{rr pale}{}
			\rrcell{5.35}{.35}{2.15}{rr hit}{$v_1$}
			\rrcell{7.5}{.35}{2.15}{rr hit}{$\cdots$}
			\rrcell{9.65}{.35}{2.15}{rr hit}{$v_{r-1}$}
			\rrcell{11.8}{.35}{2.15}{rr cell}{$v_r$}
		\end{tikzpicture}}
	\caption{Two $r$-message sampler transcripts occupy $r+1$ transmissions. The two teal entries in each overlap column are sent by the same player. The last column carries $v_r$ and the first sampler's output bit. The interior columns are shown for $r\ge3$.}
	\label{fig:rr-pairing}
\end{figure}
\endgroup
\section{The MA hierarchy with a classical or quantum last message}\label{sec:ma-hierarchy}

\begin{definition}[Type of the last message]\label{def:ma-last-type}
	Merlin supplies a shared classical proof as in \Cref{def:ma-verification}. Write $\mathsf{MA}_{r,\mathsf C}=\mathsf{MA}_r$ for the classical model. In $\mathsf{MA}_{r,\mathsf Q}$, the protocol fixes a schedule of $1\le m\le r$ alternating messages in advance. The first $m-1$ messages form a classical randomized protocol. For the last transmission the players may run a one-way quantum protocol on their classical views, using pre-shared entanglement that is untouched in previous rounds. In both models the final receiver decides. Cost is the maximum proof length plus worst-case communication, counting each bit or qubit as one unit. The corresponding polylogarithmic-cost classes are denoted by $\mathsf{MA}^{\mathrm{cc}}_{r,L}$ for $L\in\set{\mathsf C,\mathsf Q}$.
\end{definition}

\begin{lemma}[Elimination with a quantum last message]\label{lem:last-q-elimination}
	For $m\ge2$, \Cref{thm:rr-eliminate} also holds when the last message is quantum. The reduced verifier has $m-2$ classical messages followed by one quantum message to the same final receiver. The possible extra bit in the theorem costs one qubit in this model.
\end{lemma}
\begin{proof}
	Fix the proof and a lifted input $u$. Given a classical tape $\omega$, let $v_\omega\brackets{u}$ be the conditional probability that the final receiver's measurement accepts. These values lie in $[0,1]$ and have mean $v\brackets{u}$, so the independent-tape estimate in \Cref{lem:rr-cell} follows from the same Hoeffding bound. On a represented input the simulation reconstructs both classical views and leaves the shared state untouched. Running the final stage once on a uniformly selected tape therefore gives exactly the empirical acceptance probability. The choice of representatives and the mass and soundness estimates in \Cref{subsec:rr-representatives} now apply directly. On an empty family $Y$ rejects locally if it receives the last message. If $X$ receives it, $Y$ includes the indicator of a nonempty family as a computational-basis qubit, and $X$ rejects when it reads zero.
\end{proof}

\begin{theorem}[Adjacent MA hierarchies]\label{thm:ma-both-hierarchies}
	For each fixed $r\ge1$, let $P_{r,t}$ be the paired Nested Table Mixing problem of \Cref{sec:nested-table-mixing}. For either prescribed first sender and all sufficiently large powers of two $t$,
	\[
		\mathsf{R}_{r+1}\brackets{P_{r,t}}=O_r\brackets{\log t},\qquad \mathsf{MA}_{r,L}\brackets{P_{r,t}}=\Omega_r\brackets{t}\quad\text{for }L\in\set{\mathsf C,\mathsf Q}.
	\]
	The upper protocol has perfect completeness. The same family proves both strict inclusions
	\[
		\mathsf{MA}^{\mathrm{cc}}_r\subsetneq\mathsf{MA}^{\mathrm{cc}}_{r+1},\qquad \mathsf{MA}^{\mathrm{cc}}_{r,\mathsf Q}\subsetneq\mathsf{MA}^{\mathrm{cc}}_{r+1,\mathsf Q}.
	\]
\end{theorem}
\begin{proof}
	\Cref{thm:rr-hierarchy} gives the randomized upper bound with perfect completeness and the classical MA lower bound. Its sampler also gives the quantum upper protocol with an empty proof by encoding the last word in the computational basis.

	For the quantum lower bound, prepend $r-m$ dummy classical bits to an $m$-message protocol for the pair. This keeps the quantum transmission last and preserves its receiver. If padding switches the starter, choose the hard block after padding and fix the other block to a public YES input, as in \Cref{subsec:rr-pairing}. Suppose the padded total cost is $C\le t/\brackets{100\cdot2^{r-1}}$. Fix the proof and repeat the induction in \Cref{thm:rr-oriented}, using \Cref{lem:last-q-elimination} at each removal. The certified-mass recurrence, the two acceptance thresholds, and the width hypothesis are identical. Thus the last row of \Cref{fig:rr-iteration} gives a one-way verifier from the set holder to the tuple holder with
	\[
		\log\brackets{2/\delta_{r-1}}\le t/16,\qquad a_{r-1}>5/8,\qquad b_{r-1}<3/8.
	\]
	For $r=1$ these bounds hold immediately after fixing the proof. The final register has at most $C+r-1$ qubits, including all possible flags. By \Cref{lem:ntm-quantum} it requires $\Omega\brackets{t^2/\log t}$ qubits, a contradiction for sufficiently large $t$. The initial padding costs at most $r-1$ bits, so the original cost is $\Omega_r\brackets{t}$.

	Finally, \Cref{thm:rr-hierarchy} gives $t\le N\le t^{d_r}$. The same family therefore has cost $O_r\brackets{\log N}$ at budget $r+1$ and cost $\Omega_r\brackets{N^{1/d_r}}$ at budget $r$ in both models. Since each budget permits all shorter schedules, both inclusions are strict.
\end{proof}
\section{One classical message suffices for quantum proofs}
\label{app:qma-classical-message}

Suppose Merlin can send a quantum proof to Alice. Do Alice and Bob still need to exchange quantum messages? We show that a single classical message from Alice to Bob suffices with polynomial overhead.

We consider QMA communication protocols on classical inputs $\brackets{x,y}$. Merlin sees both inputs and sends his proof to Alice before the players draw their coins. Alice and Bob have no prior shared entanglement. We charge for the proof and all communication between the players. Local computation is free. We first consider private coins and return to public coins at the end.

\begin{theorem}\label{thm:qma-classical-message_detail}
	Let $f$ be a partial Boolean function with a QMA communication protocol of cost $c$ and error at most $1/3$. Then $f$ has a QMA protocol of cost $\poly\brackets{c+1}$ and error at most $1/3$ in which Alice sends a single classical message to Bob and Bob outputs the answer.

	If the starting protocol already uses a $w$-qubit proof and a single $m$-qubit message from Alice to Bob, the total cost is $O\brackets{d^4\log\brackets{2d}}$, where $d=1+w+m$.
\end{theorem}

\paragraph{Overview of the proof.}
Raz and Shpilka~\cite[Theorem~7]{raz2004power} reduce QMA communication to Linear Subspaces Distance. As observed by Klauck and Podder~\cite[Appendix~A]{klauck2014resultsquantummessages}, this gives a protocol in which Alice sends one quantum message to Bob. How can Alice check what Bob would do with this message without knowing $y$?

We use unitary synthesis to write Bob's computation as a fixed circuit with queries to a Boolean function $h_y$. Merlin gives Alice a history state of the entire computation, including the step in which Alice prepares her message. Alice can check every step locally except the queries to $h_y$.

The difficulty is that a quantum query may involve a superposition of addresses. Measuring the address in the middle of the computation could change its outcome. Here Alice only needs to check whether two consecutive states are consistent with one query. Since the query leaves the address unchanged, this check decomposes into a separate test for each address. Alice can measure the address $z$ while preserving the interference between the two clock values. The remaining test depends on $y$ only through the bit $h_y\brackets{z}$. Alice can therefore send Bob a classical address and a claimed answer.

\begin{proof}
	Fix the one-way protocol and put $d=1+w+m$ as above. The reduction gives $d=\poly\brackets{c+1}$.

	\paragraph{Preparing the message.}
	We let Bob make the final decision by including any rejection by Alice in her message. We reduce both errors to at most $1/512$ by a constant number of parallel repetitions followed by majority vote. On a YES input Merlin supplies independent copies of an honest proof. On a NO input let $F$ be the acceptance operator on one proof, so $F\le I/3$. The majority test is diagonal in the product eigenbasis of $F$, since the two outcomes have operators $F$ and $I-F$. Each eigenvalue is the probability that a majority of independent trials succeed, with each success probability at most $1/3$. Thus the same Chernoff bound applies even if Merlin entangles the proofs across repetitions.

	Let $A_x$ be a unitary implementation of Alice's channel from the amplified proof to her message. We keep its environment. This uses $O\brackets{d}$ qubits since a channel from $a$ to $b$ qubits admits an environment of at most $a+b$ qubits. Write $B_y$ for Bob's acceptance operator on the message. Bob can apply a unitary $V_y$ extending
	\[
		\ket{\phi}\ket{0}\longmapsto
		\brackets{\sqrt{I-B_y}\ket{\phi}}\ket{0}
		+\brackets{\sqrt{B_y}\ket{\phi}}\ket{1}
	\]
	and measure the last qubit. Thus we need to synthesize a unitary on only $O\brackets{d}$ qubits, regardless of Bob's original workspace.

	\paragraph{Encoding Bob's input.}
	OpenAI~\cite[Theorem~1.1]{openai2026unitary} proved that a fixed quantum circuit with access to a suitably chosen Boolean oracle can approximate any unitary of a given size to constant error. For the quantitative bound we use the result of Berry, Rawat, Simon and Low~\cite[Theorem~A.1]{berry2026linear}. At diamond-norm error $1/512$, their circuit for $V_y$ uses $O\brackets{d}$ queries and $O\brackets{d^2\log\brackets{2d}}$ qubits. Only the oracle depends on $y$. Its action is given by
	\[
		O_y\ket{z,b}=\ket{z,b\oplus h_y\brackets{z}}.
	\]
	Bob can evaluate $h_y$ locally. The diamond-norm guarantee applies even when the message is entangled with Alice's environment.

	Group consecutive gates known to Alice into one unitary, including $A_x$ in the first group. Write $U_1,\ldots,U_T$ for the resulting steps, $W_0=I$ and $W_t=U_t\cdots U_1$. There are $L=T+1=O\brackets{d}$ clock values and $S=O\brackets{d^2\log\brackets{2d}}$ work qubits. Let $P$ project onto the subspace where all ancillas start at zero and the proof is unrestricted. Let $Q$ project onto rejection of the output qubit. With $\eps=1/256$, amplification and synthesis give
	\begin{equation}\label{eq:qmac-endpoints}
		\begin{aligned}
			f\brackets{x,y}=1 &\implies \norm{QW_T\xi}^2\le\eps
				&&\text{for some unit vector }\xi\in\operatorname{im}P,\\
			f\brackets{x,y}=0 &\implies \norm{QW_Tg}^2\ge\brackets{1-\eps}\norm{g}^2
				&&\text{for every }g\in\operatorname{im}P.
		\end{aligned}
	\end{equation}
	Including $A_x$ is essential. Otherwise Merlin could start the history with a message that Alice could never produce on input $x$.

	\paragraph{Testing a history state.}
	Each block of Merlin's proof consists of an $L$-dimensional clock and the $S$ work qubits. On a YES input, the honest block is
	\[
		\ket{\eta_\xi}=\frac{1}{\sqrt L}\sum_{t=0}^T\ket{t}\otimes W_t\xi.
	\]
	We check the initial state, the final decision and the transitions between consecutive times. The endpoint rejection projectors are
	\[
		H_{\mathsf{in}}=\ketbra{0}{0}\otimes\brackets{I-P},\qquad
		H_{\mathsf{out}}=\ketbra{T}{T}\otimes Q.
	\]
	For the transition at time $t$, define
	\[
		R_t=\bra{t}\otimes I-\bra{t-1}\otimes U_t,\qquad
		H_t=\tfrac12 R_t^\dagger R_t.
	\]
	Indeed, $R_tR_t^\dagger=2I$, so $H_t$ is a projector. On a state $\sum_j\ket{j}\otimes a_j$ it rejects with probability $\tfrac12\norm{a_t-U_ta_{t-1}}^2$.

	Alice chooses one of four tests uniformly. In the first she tests $H_{\mathsf{in}}$. In the second she tests $H_{\mathsf{out}}$ with probability $1/L$ and otherwise accepts. The last two tests check the odd and even transitions, respectively. For either parity the clock pairs $\set{t-1,t}$ are disjoint. Alice measures which pair contains the clock and tests $H_t$ on that pair, accepting on an unpaired clock value. She learns the pair while preserving coherence between its two times. The rejection operator of one block is therefore
	\begin{equation}\label{eq:qmac-test}
		H=\frac14\brackets{H_{\mathsf{in}}+\sum_{t=1}^T H_t+\frac1L H_{\mathsf{out}}}.
	\end{equation}

	\paragraph{How does Alice check an oracle query?}
	Suppose $U_t=O_y$ and let $\ket{\psi}$ be the state just before the query. Conditioned on the clock pair $\set{t-1,t}$, the honest history is
	\[
		\frac{1}{\sqrt 2}\brackets{\ket{t-1}\ket{\psi}+\ket{t}O_y\ket{\psi}}.
	\]
	Let $X_t$ exchange $\ket{t-1}$ and $\ket{t}$. Since $O_y^2=I$, applying $X_t\otimes O_y$ exchanges the two terms and hence fixes the honest history. In fact, expanding $\tfrac12 R_t^\dagger R_t$ on this clock pair gives
	\begin{equation}\label{eq:qmac-oracle}
		H_t=\frac{I-X_t\otimes O_y}{2},\qquad
		O_y=\sum_z\ketbra{z}{z}\otimes X^{h_y\brackets{z}}.
	\end{equation}
	Here $X$ flips the answer qubit. Since the oracle leaves the address unchanged, $H_t$ is block diagonal in the address basis. Alice can therefore measure the address $z$ without changing the rejection probability. It remains to check whether $X_t\otimes X^{h_y\brackets{z}}$ has outcome $+1$.

	How can Alice do this without knowing $h_y\brackets{z}$? The key is phase kickback. Alice measures the answer qubit in the basis $\ket{\pm}=\brackets{\ket{0}\pm\ket{1}}/\sqrt 2$ and then measures $X_t$ on the clock. Write $b,s\in\set{-1,1}$ for the respective outcomes. Suppose first that $b=-1$. Since $X\ket{-}=-\ket{-}$, we have
	\[
		O_y\ket{z}\ket{-}=(-1)^{h_y\brackets{z}}\ket{z}\ket{-}.
	\]
	Thus, in an honest history, the clock is now in the state
	\[
		\frac{\ket{t-1}+(-1)^{h_y\brackets{z}}\ket{t}}{\sqrt 2}.
	\]
	The answer to the query is encoded in the relative phase between the two clock values. Measuring the exact time would destroy this phase. Measuring $X_t$ instead gives $s=+1$ if $h_y\brackets{z}=0$ and $s=-1$ if $h_y\brackets{z}=1$. Alice sends $z$ and the claimed answer $\brackets{1-s}/2$ to Bob, who checks it against $h_y\brackets{z}$. If $b=+1$, then $X\ket{+}=\ket{+}$, so the oracle acts trivially for either value of $h_y\brackets{z}$. In this case Alice checks $s=+1$ herself and sends the verdict.

	Why does this work even for a dishonest history? For every $y$, the three measurements jointly diagonalize~\eqref{eq:qmac-oracle}. On outcomes $z,b,s$, the eigenvalue of $H_t$ is
	\[
		\frac{1-s\,b^{h_y\brackets{z}}}{2}.
	\]
	The test rejects exactly when this eigenvalue is one. Hence it implements $H_t$ on every state, even if the block is entangled with the rest of Merlin's proof.

	\paragraph{Completeness and soundness.}
	On a YES input the honest history passes the initial and transition tests with certainty. The clock is at $T$ with probability $1/L$. We test the output with the additional factor $1/L$ in~\eqref{eq:qmac-test} so that constant synthesis error suffices. Thus
	\[
		\bra{\eta_\xi}H\ket{\eta_\xi}\le\frac{\eps}{4L^2}=\frac{1}{1024L^2}.
	\]

	On a NO input let $\ket{\eta}=\sum_{t=0}^T\ket{t}\otimes a_t$ be any unit vector. Put $g=Pa_0$ and
	\[
		D=4\bra{\eta}H\ket{\eta}
		=\norm{\brackets{I-P}a_0}^2+
		\frac12\sum_{t=1}^T\norm{a_t-U_ta_{t-1}}^2+\frac1L\norm{Qa_T}^2.
	\]
	If $D$ is small, the entire history must stay close to the computation starting from $g$. Indeed, telescoping and Cauchy--Schwarz give
	\[
		\norm{a_t-W_tg}\le\norm{\brackets{I-P}a_0}+\sum_{j=1}^t\norm{a_j-U_ja_{j-1}}
		\le\sqrt{\brackets{1+2t}D}\le\sqrt{2LD}.
	\]
	At time $T$,~\eqref{eq:qmac-endpoints} now implies
	\[
		\sqrt{1-\eps}\,\norm{g}\le\norm{QW_Tg}
		\le\norm{Qa_T}+\norm{a_T-W_Tg}\le\brackets{1+\sqrt2}\sqrt{LD}.
	\]
	Since $\sum_t\norm{a_t}^2=1$, we obtain
	\[
		\frac1{\sqrt L}\le\max_t\norm{a_t}\le\norm{g}+\sqrt{2LD}\le 5\sqrt{LD}.
	\]
	Hence $D\ge 1/\brackets{25L^2}$ and $H\ge I/\brackets{100L^2}$.

	\paragraph{One proof and one classical message.}
	Merlin sends $K=128L^2$ blocks in a single proof. Alice tests them independently and sends all her classical records together. Bob accepts if every block passes. On a YES input, independent honest blocks give acceptance probability at least $1-K/\brackets{1024L^2}=7/8$. On a NO input, even if Merlin entangles the blocks, the acceptance probability is at most
	\[
		\norm{\brackets{I-H}^{\otimes K}}\le
		\brackets{1-\frac{1}{100L^2}}^K\le e^{-128/100}<1/3.
	\]
	Each block uses $S+\lceil\log L\rceil$ qubits and each record uses at most $S+O\brackets{1}$ bits. Thus the total cost is $O\brackets{d^4\log\brackets{2d}}$.
\end{proof}

\paragraph{Which synthesis bound do we need?}
The original synthesis theorem of \mbox{OpenAI}~\cite[Theorem~1.1]{openai2026unitary} already gives polynomial overhead. First amplify the one-way protocol to error $1/12$. Synthesizing Bob's entire measurement with full diamond-norm error $1/2$ changes its acceptance probability by at most $1/4$. The resulting error is at most $1/3$, so a constant number of repetitions with a coherent majority vote gives~\eqref{eq:qmac-endpoints} with polynomially many queries and work qubits.

\paragraph{Public randomness.}
Suppose the original protocol uses public coins drawn after Merlin sends a $p$-qubit proof. We adapt Newman's sampling argument~\cite{newman1991private}. The same list of public seeds must approximate the acceptance probability for \emph{every} proof, since Merlin knows the list.

Let $N$ be the total input length. For each input pair, write $F_r$ for the acceptance operator on the proof at public seed $r$, averaged over private coins. A $1/4$-net $\cal{V}$ of the unit sphere in $\mathbb C^{2^p}$ has size at most $9^{2\cdot 2^p}$. By Hoeffding's inequality and a union bound over all input pairs and all $v\in\cal{V}$, we can fix a list of $O\brackets{N+2^p}$ seeds such that the empirical and true means of $\bra{v}F_r\ket{v}$ differ by at most $1/24$. For each input let $D'$ be the difference of the two mean operators. Approximating a unit eigenvector of largest absolute eigenvalue by a net point gives
\[
	\norm{D'}\le\max_{v\in\cal{V}}\abs{\bra{v}D'\ket{v}}+\tfrac12\norm{D'}
	\le\tfrac1{24}+\tfrac12\norm{D'}.
\]
Thus the acceptance probability changes by at most $1/12$ on every proof. Alice can privately sample a list index and send it to Bob using $O\brackets{p+\log\brackets{2+N}}$ bits. We do this in the original protocol, amplify to restore the gap, and then apply \Cref{thm:qma-classical-message_detail}. The final protocol still uses one classical message. In particular, restricting the verifiers to one classical message and private coins leaves $\QMA^{\mathrm{cc}}$ unchanged in this model.

\printbibliography

@misc{klauck2014resultsquantummessages,
      title={Two Results about Quantum Messages}, 
      author={Hartmut Klauck and Supartha Podder},
      year={2014},
      eprint={1402.4312},
      archivePrefix={arXiv},
      primaryClass={quant-ph},
      url={https://arxiv.org/abs/1402.4312}, 
}

@article{miltersen1998asymmetric,
  title={On data structures and asymmetric communication complexity},
  author={Miltersen, Peter Bro and Nisan, Noam and Safra, Shmuel and Wigderson, Avi},
  journal={Journal of Computer and System Sciences},
  volume={57},
  number={1},
  pages={37--49},
  year={1998},
  publisher={Elsevier},
  doi={10.1006/jcss.1998.1577}
}

@article{nisan1993rounds,
  title={Rounds in communication complexity revisited},
  author={Nisan, Noam and Wigderson, Avi},
  journal={SIAM Journal on Computing},
  volume={22},
  number={1},
  pages={211--219},
  year={1993},
  publisher={SIAM}
}

@article{papadimitriou1984communication,
  author  = {Papadimitriou, Christos H. and Sipser, Michael},
  title   = {Communication Complexity},
  journal = {Journal of Computer and System Sciences},
  year    = {1984},
  volume  = {28},
  number  = {2},
  pages   = {260--269},
  doi     = {10.1016/0022-0000(84)90069-2}
}

@inproceedings{babai1986classes,
  author    = {Babai, L{\'a}szl{\'o} and Frankl, P{\'e}ter and Simon, J{\'a}nos},
  title     = {Complexity Classes in Communication Complexity Theory},
  booktitle = {27th Annual Symposium on Foundations of Computer Science ({FOCS})},
  year      = {1986},
  pages     = {337--347},
  doi       = {10.1109/SFCS.1986.15}
}

@article{duris1987lower,
  author  = {{\v D}uri{\v s}, Pavol and Galil, Zvi and Schnitger, Georg},
  title   = {Lower Bounds on Communication Complexity},
  journal = {Information and Computation},
  year    = {1987},
  volume  = {73},
  number  = {1},
  pages   = {1--22},
  doi     = {10.1016/0890-5401(87)90037-X}
}

@inproceedings{raz2004power,
  author    = {Raz, Ran and Shpilka, Amir},
  title     = {On the Power of Quantum Proofs},
  booktitle = {19th Annual {IEEE} Conference on Computational Complexity ({CCC})},
  year      = {2004},
  pages     = {260--274},
  doi       = {10.1109/CCC.2004.1313849}
}

@article{sen2008predecessor,
  author  = {Sen, Pranab and Venkatesh, S.},
  title   = {Lower Bounds for Predecessor Searching in the Cell Probe Model},
  journal = {Journal of Computer and System Sciences},
  year    = {2008},
  volume  = {74},
  number  = {3},
  pages   = {364--385},
  doi     = {10.1016/j.jcss.2007.06.016}
}

@article{yehudayoff2020pointer,
  author  = {Yehudayoff, Amir},
  title   = {Pointer Chasing via Triangular Discrimination},
  journal = {Combinatorics, Probability and Computing},
  year    = {2020},
  volume  = {29},
  number  = {4},
  pages   = {485--494},
  url     = {https://doi.org/10.1017/S0963548320000085}
}

@misc{klauck2011arthur,
      title={On Arthur Merlin Games in Communication Complexity}, 
      author={Hartmut Klauck},
      year={2011},
      eprint={1101.0523},
      archivePrefix={arXiv},
      primaryClass={cs.CC},
      url={https://arxiv.org/abs/1101.0523}, 
}

@misc{openai2026unitary,
  author       = {{OpenAI}},
  title        = {Polynomial-Time Unitary Synthesis from a Boolean Oracle},
  year         = {2026},
  month        = oct,
  howpublished = {OpenAI Math Preprint},
  url          = {https://github.com/openai/math/blob/main/preprints/Polynomial-Time-Unitary-Synthesis-from-a-Boolean-Oracle-October-5-2026/paper.pdf},
  note         = {Accessed: 2026-12-18}
}

@misc{berry2026linear,
  author        = {Dominic W. Berry and Abhishek S. Rawat and Sophia Simon and Guang Hao Low},
  title         = {Linear-query unitary synthesis with a classically computable {Boolean} oracle},
  year          = {2026},
  eprint        = {2612.20543},
  archivePrefix = {arXiv},
  primaryClass  = {quant-ph},
  url           = {https://arxiv.org/abs/2612.20543}
}

@article{newman1991private,
  author  = {Ilan Newman},
  title   = {Private vs. Common Random Bits in Communication Complexity},
  journal = {Information Processing Letters},
  volume  = {39},
  number  = {2},
  pages   = {67--71},
  year    = {1991},
  doi     = {10.1016/0020-0190(91)90157-D}
}

\end{document}